\documentclass[a4paper,fleqn]{cas-dc}

\usepackage[numbers]{natbib}
\usepackage{amssymb}

\usepackage{graphicx} 
\usepackage{amsmath}
\usepackage{amsbsy}
\usepackage{amsthm}
\usepackage[normalem]{ulem}
\usepackage{amssymb}
\usepackage{braket}
\usepackage{multirow}
\usepackage{mathtools}
\usepackage[dvipsnames]{xcolor}
\usepackage{xurl}
\usepackage{caption}
\usepackage{algorithm}
\usepackage[indLines=true]{algpseudocodex}
\usepackage{threeparttable}
\usepackage{bbding}
\usepackage{setspace} 
\usepackage{tabularx}

\usepackage{tablefootnote}
\usepackage{hyperref}

\let\oldState\State
\renewcommand{\State}{\normalcolor\oldState}

\let\oldStatex\Statex
\renewcommand{\Statex}{\normalcolor\oldStatex}

\usepackage{pifont}
\newcommand{\cmark}{\ding{51}}
\newcommand{\xmark}{\ding{55}}

\def\tsc#1{\csdef{#1}{\textsc{\lowercase{#1}}\xspace}}
\tsc{WGM}
\tsc{QE}

\ExplSyntaxOn
\cs_gset:Npn \__first_footerline:
{
  \group_begin:
  \small
  \sffamily
  \__short_authors:
  \group_end:
}
\ExplSyntaxOff

\begin{document}
\let\WriteBookmarks\relax
\def\floatpagepagefraction{1}
\def\textpagefraction{.001}

\shorttitle{}    

\shortauthors{M. Blomquist \textit{et al.}}  

\title [mode = title]{Subspace Enrichment for Distributed-Memory Real-Space Parallel DMRG}  



%

\author[1]{Matthew Blomquist}[orcid=0000-0002-0639-7251]

\cormark[1]

\ead{MBlomquist@lbl.gov}


\credit{Conceptualization, Methodology, Software, Validation, Writing - Original Draft, Writing - Review \& Editing}

\affiliation[1]{organization={National Energy Research Scientific Computing Center, Lawrence Berkeley National Laboratory},
            addressline={1 Cyclotron Road}, 
            city={Berkeley},
            postcode={94720}, 
            state={CA},
            country={USA}}

\author[2,3]{Gregor Dai\ss{}}[orcid=0000-0002-0989-5985]

\credit{Software, Writing - Original Draft, Writing - Review \& Editing}

\affiliation[2]{organization={Center for Quantum Computing, Los Alamos National Laboratory},
            addressline={Trinity Drive}, 
            city={Los Alamos},
            postcode={87545}, 
            state={NM},
            country={USA}}

\affiliation[3]{organization={Computing, Algorithms, and Inference (CAI) division, Applied Computer Science, Los Alamos National Laboratory},
            addressline={Bikini Atoll Rd}, 
            city={Los Alamos},
            postcode={87545}, 
            state={NM},
            country={USA}}

\author[4]{Alec Dektor}[orcid=0000-0003-4496-6870]

\credit{Conceptualization, Methodology, Writing - Review \& Editing}

\affiliation[4]{organization={Applied Math and Computational Research, Lawrence Berkeley National Laboratory},
            addressline={1 Cyclotron Road}, 
            city={Berkeley},
            postcode={94720}, 
            state={CA},
            country={USA}}

\author[2,5]{Elijah Pelofske}[orcid=0000-0003-2673-796X]

\credit{Methodology, Conceptualization, Visualization, Writing - Original Draft, Writing - Review \& Editing, Funding acquisition}

\affiliation[5]{organization={Theoretical Division, Quantum \& Condensed Matter Physics, Los Alamos National Laboratory},
            addressline={Bikini Atoll Rd}, 
            city={Los Alamos},
            postcode={87545}, 
            state={NM},
            country={USA}}

\author[6]{Philip Fackler}[orcid=0000-0003-4837-6181]

\credit{Software, Writing - Original Draft, Writing - Review \& Editing}

\affiliation[6]{organization={Computer Science and Mathematics Division, Oak Ridge National Laboratory},
            addressline={1 Bethel Valley Road}, 
            city={Oak Ridge},
            postcode={37831}, 
            state={TN},
            country={USA}}
\affiliation[7]{organization={Theoretical Division, Applied Mathematics \& Plasma Physics, Los Alamos National Laboratory},
            addressline={Bikini Atoll Rd}, 
            city={Los Alamos},
            postcode={87545}, 
            state={NM},
            country={USA}}

\author[6]{William Godoy}[orcid=0000-0002-2590-5178]
\credit{Software, Writing - Original Draft, Writing - Review \& Editing}

\author[2,7]{Abhijith Jayakumar}[orcid=0000-0001-5297-8033]

\credit{Conceptualization, Methodology, Software, Writing - Review \& Editing}

\author[1]{Katherine Klymko}[orcid=0000-0002-4158-5776]
\credit{Conceptualization, Methodology, Writing - Review \& Editing, Supervision}

\author[1]{Neil Mehta}[orcid=0009-0009-7181-7433]
\credit{Writing - Review \& Editing, Project administration}

\author[6]{Pedro Valero-Lara}[orcid=0000-0002-1479-4310]

\credit{Software, Writing - Original Draft, Writing - Review \& Editing}

\author[2,3,5]{Patrick Diehl}[orcid=0000-0003-3922-8419]
\credit{Conceptualization, Methodology, Software, Writing - Original Draft, Writing - Review \& Editing, Supervision, Project administration, Funding acquisition}

\author[1]{Ermal Rrapaj}[orcid=0000-0002-3222-7010]
\credit{Conceptualization, Software, Methodology, Writing - Original Draft, Writing - Review \& Editing, Supervision, Project administration}

\cortext[1]{Corresponding author}


\begin{abstract}
The density-matrix renormalization group (DMRG) is a leading numerical method for computing ground states of strongly correlated quantum systems, but its inherently sequential sweep structure limits the system sizes and bond dimensions accessible in practice. Real-space parallel DMRG alleviates this bottleneck by partitioning the matrix product state across processors and updating partitions concurrently, distributing both computation and memory. However, increasing the number of partitions slows per-sweep convergence relative to serial DMRG and, in systems with periodic or long-range couplings, two-site updates can stall in local minima. In this work, we extend real-space parallel DMRG with subspace-enrichment methods–including single-site DMRG with density-matrix correction (DMRG1c), strictly single-site DMRG (DMRG3s), controlled bond expansion (CBE), and alternating minimum energy (AMEn)--as well as hybrid variants. We benchmark these algorithms on a 100-site periodic spin-1 Heisenberg chain and a frustrated $12 \times 12$ triangular-lattice Heisenberg cylinder up to a bond dimension of $7{,}516$, examining stability, per-sweep convergence, and strong scaling. While local subspace enrichment improves convergence in serial and low-rank runs, global-residual methods such as AMEn can oscillate or stagnate at higher partition counts. To mitigate rank dependent convergence degradation on periodic systems, we introduce a global Ritz correction that fits a low-rank approximation of the global residual and combines it with the distributed state via a Rayleigh–Ritz step. Overall, we find the single-site methods with subspace enrichment, particularly DMRG1c, DMRG3s, and CBE, deliver a substantially better mix of parallel scalability and convergence behavior than the distributed two-site DMRG and that our global Ritz correction approach achieves the lowest, nearly rank-independent, error on the periodic chain.
\end{abstract}




\maketitle

\section{Introduction}

Introduced by White in 1992 \cite{White:1992,White:1993}, the density-matrix renormalization group (DMRG) has become one of the most powerful numerical methods for studying one-dimensional quantum lattice systems \cite{Schollock:2005,Hallberg:2006,Verstraete:2023}. DMRG is commonly formulated as variational optimization over matrix product states (MPS), a tensor-network representation whose bond dimension controls how much entanglement can be represented \cite{Fannes:1992,Eisert:2010}. Although particularly effective for ground states of one-dimensional systems, DMRG and related MPS methods have been applied to higher-dimensional quantum lattices \cite{stoudenmire2012twodims}, finite-temperature and dynamical calculations \cite{Verstraete:2004,Feiguin:2005,White-Feiguin:2004,Vidal:2004}, as well as problems in quantum chemistry \cite{Baiardi:2020} and nuclear physics \cite{Dukelsky:2001,Thakur:2008,Papadimitriou:2013,Gibbs:2026}.

Despite this broad applicability, challenging systems can require large MPS bond dimensions that place substantial demands on both memory and compute. For example, representing a two-dimensional lattice as an MPS requires ordering its sites along a one-dimensional chain, and the bond dimension needed to capture its entanglement can grow rapidly with lattice width. Both MPS storage and the cost of local DMRG updates increase with the bond dimension $\chi$ (see Table~\ref{tab:dmrg_complexity}), limiting the problems that can be solved efficiently on a single computing node. Distributed-memory algorithms offer a natural remedy to these challenges by spreading the calculation across multiple nodes, motivating the parallel methods studied here.

There are a number of approaches for performing distributed and parallel updates in DMRG. For example, the tensors and contractions within a local update can be distributed across processors \cite{Levy2020DistributedDMRG}, while \textit{ab initio} DMRG implementations can distribute work over Hamiltonian contributions, operators, and symmetry
sectors \cite{zhai2021pdmrg}. An alternative and complementary approach is to parallelize the DMRG algorithm itself as done in the real-space parallelism framework of Stoudenmire and White \cite{stoudenmire2013pdmrg}. This parallelism-over-sites approach uses a domain decomposition style technique to break the one-dimensional chain topology into multiple partitions that are updated independently with a boundary synchronization operation between partitions. This isolates the communication between independently updated partitions to boundary updates and is the framework that we build our methods from. 

In this work, we extend the real-space parallel framework to one- and two-site DMRG with several subspace-enrichment strategies. We focus on their construction in the distributed setting and compare their computational and memory costs, stability, and convergence as the number of partitions increases. In some of the examples considered here, distributed enrichment behaves differently from its serial counterpart and exhibits oscillatory or partition-dependent convergence. These observations motivate a global Ritz correction that fits a low-rank distributed residual and combines it with the current MPS through a Rayleigh--Ritz projection. Our main contributions are:
\begin{itemize}
    \item Comparison of established and hybrid subspace-enrichment methods on three Heisenberg-model benchmarks in the serial setting, providing baselines for the distributed study.

    \item Real-space parallel implementations of these methods, including method-specific partition-boundary updates and practical strategies for load balancing, symmetric boundary communication, and controlling inner sweeps.

    \item Comparison of convergence and partition-count sensitivity, together with sweep-time and memory-limit trade-offs. This includes a 144-site triangular-cylinder stress test with a scheduled bond dimension up to $\chi=7,516$.

    \item A global Ritz correction that fits a distributed residual after the local sweeps. We demonstrate its ability to reduce partition-dependent convergence difficulties and quantify its additional computational cost.
\end{itemize}

The remainder of this manuscript is organized as follows. Section~\ref{sec:dmrg} reviews one- and two-site DMRG and the subspace-enrichment methods considered here. Section~\ref{sec:distributed} describes the real-space parallel framework of Stoudenmire and White \cite{stoudenmire2013pdmrg}, our distributed implementations, the global Ritz correction, and their performance considerations. Section~\ref{sec:discussion} presents results for a periodic one-dimensional chain previously studied in the context of subspace enrichment \cite{white2005dmrg1c,dolgov2014dmrg_amen} and a frustrated two-dimensional triangular lattice. Section~\ref{sec:conclusions} summarizes our findings and provides an outlook. 

\section{Background}
\label{sec:dmrg}

\subsection{One- and two-site DMRG}
\label{sec:dmrg_background}

DMRG minimizes the Rayleigh quotient used to compute the energy, $E = \langle \psi |H| \psi \rangle / \langle \psi | \psi \rangle$, within the space of MPS. For a chain of $N$ sites, the wave-function coefficients are written as
\begin{align}
    c_{s_1\cdots s_N}
    =
    A^{[1]s_1} A^{[2]s_2} \cdots A^{[N]s_N},
\end{align}
where $s_i$ is a physical index of dimension $d$ and the dimensions of the contracted bond indices are bounded by $\chi$. The Hamiltonian is represented as a matrix product operator (MPO) with bond dimension $w$. We use $\psi$ for the full MPS, $A^{[i]}$ for a generic site tensor, $\phi_i$ for the current one-site center tensor, and $\Phi_{i,i+1}$ for a two-site supercore.

In one-site DMRG, a mixed-canonical gauge identifies a center tensor $\phi_i$ and orthonormal left and right block bases. Projecting $H$ into the space spanned by these bases and site $i$ gives a one-site effective Hamiltonian. Its lowest eigenvector updates $\phi_i$, and a QR factorization moves the orthogonality center to the next site. Because the surrounding block bases are fixed during this local optimization, a conventional one-site update cannot introduce missing bond-space directions.

Two-site DMRG instead optimizes a supercore $\Phi_{i,i+1}$ formed from neighboring tensors. An SVD splits the optimized supercore, retaining at most $\chi$ singular directions on the intervening bond. This allows that bond space to change during a sweep, at the cost of a larger local eigenproblem.

\subsection{Subspace Enrichment}
\label{sec:subspace_enrichment}

The primary goal of subspace enrichment is to enlarge the local variational space of one-site DMRG without necessarily incurring the cost of a full two-site optimization (see Table~\ref{tab:dmrg_complexity}). Methods differ in how they select the added directions and in whether expansion occurs before or after local optimization. We briefly review the methods used in this work before describing their distributed implementations. Enrichment tensors are denoted by $\eta_i$ or $\eta_{i,i+1}$. We reserve $P$ for the number of distributed partitions and $p$ for a partition index.

\begin{table*}[htbp]
\centering
\small
\setlength{\tabcolsep}{3pt}
\caption{Principal computational costs per updated site in a half-sweep and basis-growth mechanisms. Here $\chi$ is the bond dimension, $d$ the physical dimension, $w$ the MPO bond dimension, and $k$ the number of effective-Hamiltonian applications per local solve. For CBE, $\chi_{\rm exp}=\chi+\Delta$, where $\Delta$ is the number of bond states temporarily added before the solve. For AMEn, $r_z$ is the bond dimension of the residual MPS $z$. Cost entries are schematic scaling estimates with numerical prefactors suppressed.}
\label{tab:dmrg_complexity}
\begin{tabular}{@{}llllp{0.24\linewidth}@{}}
\toprule
Method & Local eigensolve & Factorization
       & Enrichment / expansion & Basis-growth mechanism \\
\midrule
DMRG2 \cite{White:1992}
  & $k\chi^3d^2w$
  & $\chi^3d^3$
  & ---
  & Two-site optimization \\

DMRG1c \cite{white2005dmrg1c}
  & $k\chi^3dw$
  & $\chi^3d^3$
  & $\chi^3d^2w$
  & Density-matrix perturbation \\

DMRG3s \cite{hubig2015dmrg3s}
  & $k\chi^3dw$
  & $\chi^3d^3$
  & $\chi^3d^2w$
  & Local subspace expansion \\

AMEn \cite{dolgov2014dmrg_amen}
  & $k\chi^3dw$
  & $\chi d(\chi+r_z)^2+r_z^3d$
  & $(\chi^2r_z+\chi r_z^2)dw$
  & Residual subspace expansion \\
  
CBE \cite{gleis2023dmrgcbe}
  & $k\chi^3dw(\chi_{\rm exp}/\chi)^2$
  & $\chi d\,\chi_{\rm exp}^{\,2}$
  & $c\chi^3dw$
  & Pre-solve bond expansion \\
\bottomrule
\end{tabular}

\vspace{0.5ex}
\begin{minipage}{\linewidth}
\footnotesize
The CBE enrichment/expansion term summarizes selection and expanded-environment work, where $c$ is implementation-dependent.
\end{minipage}
\end{table*}

\subsubsection{Density Matrix Perturbation}
\label{sec:dmrg1c}

White's corrected one-site DMRG (DMRG1c) \cite{white2005dmrg1c} uses a density-matrix perturbation to introduce new directions into the local bond space. During a rightward sweep, after optimizing the one-site tensor $\phi_i$, it forms the operator-generated tensor $M_i=L_iH_i\phi_i$ from the left Hamiltonian environment and the local MPO tensor. In addition to the usual reduced density matrix $\rho_i$ formed from $\phi_i$, the outgoing bond space is selected from
\begin{align}
    \widetilde{\rho}_i = \rho_i + \alpha_\rho \operatorname{Tr}_{\mathrm{aux}}(M_i M_i^\dagger).
    \label{eq:rho_perturbation}
\end{align}
Here $\rho_i$ acts on the space retained when selecting the outgoing bond, and $\operatorname{Tr}_{\mathrm{aux}}$ contracts the other indices of $M_i$. The parameter $\alpha_\rho$ controls the density-matrix correction. If $M_i$ has already been matricized with retained indices as rows, this correction is $M_i M_i^\dagger$, with no further trace. Diagonalizing and truncating $\widetilde \rho_i$ can retain directions absent from $\rho_i$ alone, allowing the bond dimension to grow during a one-site sweep. The correction is often referred to as perturbative noise, although its directions are generated from the Hamiltonian rather than chosen randomly. A corresponding perturbation can also be used to select the retained space after a two-site optimization. That variant retains the cost of the two-site eigensolver.

\subsubsection{Alternating Minimum Energy (AMEn)}
\label{sec:amen}

Alternating minimum energy (AMEn), introduced by Dolgov and Savostyanov \cite{dolgov2014amen, dolgov2014dmrg_amen}, enriches the local bond space using a low-rank residual MPS $z \approx (H-E) \ \psi$, where $E$ is the Rayleigh quotient of $\psi$. The exact residual gives an energy-gradient direction and vanishes when $\psi$ is an eigenvector of $H$. Residual-based enrichment therefore has a natural scale that decreases as the state converges, rather than requiring a density-matrix mixing parameter such as $\alpha_\rho$ in DMRG1c. The fitted $z$ need not vanish exactly, but maintaining it at low rank avoids forming the full residual at every local update.

Mixed Hamiltonian environments $Z_L,Z_R$ and overlap environments $ZX_L,ZX_R$ couple $z$ to $\psi$. During a one-site sweep, a projected residual tensor is formed and compressed to update $z$. After optimizing the site tensor $\phi_i$, a rightward update forms an enrichment tensor of the schematic form
\begin{align}
    \eta_i = L_i H_i \phi_i \, Z_{R,i+1}-E\,\phi_i ZX_{R,i+1}. 
\end{align}
Here the mixed right environments project the operator and overlap terms onto the residual bond space. The enrichment is appended along the outgoing bond, while
the neighboring tensor is zero-padded:
\begin{align}
    \widetilde{\phi}_i 
    = 
    \begin{bmatrix}
        \phi_i & \eta_i
    \end{bmatrix},
    \quad
    \widetilde A^{[i+1]}
    =
    \begin{bmatrix}
        A^{[i+1]} \\
        0 
    \end{bmatrix}.
\end{align}
Before truncation, these two tensors represent the same wave function as before the expansion. The added directions instead become available to the subsequent local optimization. 

AMEn is attractive because it introduces residual information without enlarging the one-site eigensolver to a two-site problem. Originally developed for linear systems in the tensor-train format \cite{dolgov2014amen}, it can often use a residual MPS with bond dimension $r_z$ much smaller than the target bond dimension $\chi$. In our two-dimensional lattice calculations, however, a small $r_z$ can become less effective when the target bond dimension increases geometrically between sweeps. Keeping pace with these large increases may require a substantially larger residual rank, reducing AMEn's cost advantage. We examine this rank-schedule dependence in Section~\ref{sec:discussion}.

\subsubsection{Strictly Single Site (DMRG3s)}
\label{sec:dmrg3s}

Maintaining the residual MPS $z$ and its mixed environments adds memory and bookkeeping to AMEn. Hubig \textit{et al.} introduced strictly single-site DMRG (DMRG3s) \cite{hubig2015dmrg3s}, which uses an explicit subspace expansion without an auxiliary residual MPS. On a rightward sweep, it forms an enrichment tensor from the left-projected action of the Hamiltonian on the optimized site tensor $\phi_i$,
\begin{align}
    M_i = L_i H_i \phi_i, \qquad \eta_i = \alpha_{\rm s} M_i.
\end{align}
The parameter $\alpha_{\rm s}$ controls the amplitude of the appended directions during truncation. The unweighted tensor $M_i$ is the operator-generated candidate used in DMRG1c. DMRG3s instead scales, reshapes, and appends it directly to the MPS. Combining the unmatched MPO and outgoing MPS indices into an expansion bond gives the reshaped tensor $\widetilde\eta_i$. As in AMEn, this tensor is appended to the optimized site tensor while the neighboring tensor is zero-padded,
\begin{align}
    \widehat \phi_i = \begin{bmatrix}
        \phi_i & \widetilde \eta_i
    \end{bmatrix}, \quad
    \widehat A^{[i+1]}
    =
    \begin{bmatrix}
        A^{[i+1]} \\
        0
    \end{bmatrix}.
\end{align}
The represented state is unchanged before truncation. An SVD of $\widehat \phi_i$ then selects the outgoing bond space without a perturbed density-matrix eigendecomposition. Thus DMRG3s replaces AMEn's fitted residual with a local operator-generated expansion, while retaining a one-site local eigensolver.

\subsubsection{Controlled Bond Expansion (CBE)}
\label{sec:cbe_serial}

Controlled bond expansion (CBE), introduced by Gleis \textit{et al.} \cite{gleis2023dmrgcbe}, aims to recover useful directions from the two-site variational space while retaining a one-site local eigensolver. Its ``shrewd selection'' procedure uses a two-step SVD to identify a limited set of directions outside the current one-site bond space that are relevant to the action of $H$ on $\psi$. These directions form a truncated expansion basis $B_{\mathrm{tr}}$.

Unlike AMEn and DMRG3s, which append directions after the local optimization, CBE expands the bond before the local eigensolve. During a rightward sweep, the center tensor is zero-padded and the incoming bond of the neighboring right-isometric tensor is expanded,
\begin{align}
    \widehat{\phi}_i 
    =
    \begin{bmatrix}
        \phi_i & 0
    \end{bmatrix}, \quad
    \widehat A^{[i+1]}
    =
    \begin{bmatrix}
        A^{[i+1]} \\
        B_{\mathrm{tr}}
    \end{bmatrix}.
\end{align}
This leaves the represented state unchanged at the point of expansion. After updating the right environment, a one-site eigensolver optimizes the center tensor in the enlarged space. An SVD then moves the orthogonality center and truncates the bond to the target dimension. CBE requires no mixing parameter, because the new directions participate directly in the variational optimization. The subsequent truncation, however, need not decrease the energy.

Because the selected directions are drawn from a local two-site construction, their effectiveness depends on the problem. In the long-range-interaction examples studied here, we find cases where CBE and two-site DMRG stagnate while operator-generated or residual-based enrichment continues to converge. Conversely, when two-site DMRG converges well, CBE often performs similarly while using a less expensive one-site local eigensolver. We return to this behavior in Section~\ref{sec:discussion}.

\subsubsection{Hybrid Enrichment Methods}
\label{sec:hybrid-enrichment}

Given the limitations of DMRG2 and CBE in resolving long-range interactions, we can naturally incorporate global residual enrichment using AMEn. In both DMRG2 and CBE, the local optimization and the bond expansion only see the Hamiltonian through the environment blocks $L$ and $R$, which are built from the current MPS. Consequently, some directions relevant to distant interactions may be poorly represented in the current local projected problem. Residual enrichment provides an additional route for introducing such directions. AMEn addresses exactly this gap. It maintains a low-rank approximation of the global residual and uses it to inject directions that the local subspace cannot generate on its own. In these hybrid methods, such as DMRG2+AMEn and CBE+AMEn, the bond growth is left to the two-site subspace or to the CBE expansion, so the residual rank $r_z$ only needs to be large enough to carry the missing non-local information rather than to drive the growth of $\chi$.

In DMRG2+AMEn, each step of a right sweep begins with the standard two-site update. The supercore $\Phi_{i,i+1}$ is formed and optimized with the two-site effective Hamiltonian, giving an energy $E$. In the serial mixed-canonical gauge, this local eigenvalue equals the Rayleigh quotient of the optimized MPS before truncation. We then update the residual MPS at the same two sites by projecting $(H-E)\psi$ onto the left and right interfaces of $z$ and truncating the result to rank $r_z$ with an SVD. Next, we form an enrichment tensor $\eta_{i,i+1}$ by applying the same residual operator to $\Phi_{i,i+1}$, but with the left interface taken from $\psi$ and the right interface taken from $z$. This makes $\eta_{i,i+1}$ compatible with $\Phi_{i,i+1}$ on its left and physical legs, while its right leg spans the residual directions beyond site $i+1$. The enrichment is stacked onto the supercore along the bond between sites $i+1$ and $i+2$,
\begin{align}
    \begin{bmatrix}
        \Phi_{i,i+1} & \eta_{i,i+1}
    \end{bmatrix}
\end{align}
and the next tensor is padded with zeros,
\begin{align}
    \begin{bmatrix}
        A^{[i+2]} \\
        0
    \end{bmatrix},
\end{align}
so that the represented state is unchanged. Finally, the enriched supercore is reshaped across the $i \mid i+1$ bond and truncated by SVD to produce the new site tensors at bond dimension $\chi$. The residual information influences the central bond through the SVD, and it enters the far bond through the zero-padded tensor, which the next two-site update will optimize. The left sweep is the mirror image, with the enrichment stacked along the bond between sites $i-1$ and $i$. At the exterior edges of the chain, where no two-site supercore is available, a standard one-site AMEn step is used.

CBE+AMEn is constructed by using CBE as a drop-in replacement for the one-site DMRG in the standard AMEn formulation. At each step, the CBE bond expansion is carried out exactly as described above in Section~\ref{sec:cbe_serial}. Then, the one-site optimization of the local tensor is performed using the expanded basis. Finally, this optimized tensor is used to update the residual MPS and the residual enrichment is placed onto the optimized tensor. In contrast to DMRG2+AMEn, both the CBE expansion and the AMEn enrichment act on the same bond, the one the sweep is about to cross. Both the eigensolver and the SVD retain the one-site cost of CBE.

In both DMRG2+AMEn and CBE+AMEn, the residual rank $r_z$ can be kept much lower than in standalone AMEn, where the enrichment is also responsible for growing the bond dimension. In practice, we have found that $r_z = 25$ is usually sufficient for DMRG2 and CBE to recover the per-sweep convergence of DMRG1c, AMEn, and DMRG3s. In Section~\ref{sec:periodic_chain}, we demonstrate this on a benchmark in which DMRG2 typically becomes trapped in a local minimum.

\section{Distributed Implementation}
\label{sec:distributed}

\subsection{Real-Space Parallelism}
\label{sec:real-space}

To parallelize DMRG across distributed-memory systems, we build on the real-space parallel formulation of Stoudenmire and White \cite{stoudenmire2013pdmrg}. In a conventional DMRG sweep, a single orthogonality center moves sequentially along the MPS chain. Real-space parallelism instead divides the chain into $P$ contiguous partitions and uses a mixed-canonical representation that permits local sweeps in different partitions to proceed concurrently.

Consider a boundary between neighboring partitions, with boundary site tensors $A_L$ and $A_R$. Denote their two-site boundary tensor by $\Phi_{\partial}$, and write its truncated SVD as $\Phi_{\partial} \simeq U \Lambda W$. Let $V$ invert the retained, nonzero singular values, so that $\Lambda V=I$ on the retained subspace. Absorbing $\Lambda$ into both boundary tensors gives
\begin{align}
    \Phi_{\partial}
    \simeq 
    U \Lambda W
    = ( U \Lambda) V (\Lambda W)
    =A_L V A_R, \nonumber \\ 
    A_L
    = 
    U \Lambda, \quad 
    A_R = \Lambda W.
    \label{eq:inverse_canonical_split}
\end{align}
The approximation allows for truncation in the SVD. Without truncation, the equality to the original $\Phi_{\partial}$ is exact, but potentially numerically unstable. The inverse singular-value matrix $V$ acts as a shared \textit{glue matrix} between partitions. This representation allows each partition to maintain its own local orthogonality center while remaining part of a single distributed MPS.

The partitions perform staggered local sweeps. In the first half-sweep, even-numbered MPI ranks sweep to the right and odd-numbered ranks sweep to the left. In the second half-sweep, the sweeps on each partition reverse direction. Interior updates follow the corresponding serial DMRG method. When neighboring ranks meet at a shared boundary, they combine their updated boundary tensors using the glue matrix retained from the preceding boundary split,
\begin{align}
    \Phi_{\partial}'=A_L'VA_R'.
    \label{eq:boundary_merge}
\end{align}
This supercore serves as the initial guess for the two-site optimization. We denote the optimized result by $\Phi_{\partial}$. The optimized tensor is then split again as in Eq.~\eqref{eq:inverse_canonical_split}, producing updated boundary tensors and a new glue matrix. Because the neighboring partitions have evolved independently since the previous boundary update, the effectiveness of this initial guess depends on how much their shared bond space has changed.

Each partition also holds Hamiltonian boundary environments $L_e$ and $R_e$, which encode the portions of the chain outside its local block. These environments are refreshed through the shared-boundary updates but can become stale while neighboring ranks sweep concurrently. Their construction and communication are therefore important parts of the distributed algorithm. For MPS bond dimension $\chi$ and MPO bond dimension $w$, a Hamiltonian boundary environment contains $\mathcal{O}(\chi^2 w)$ entries.

\subsection{Distributed Subspace Enrichment Methods}
\label{sec:distributed_enrichment}

Real-space parallelism divides the MPS into contiguous partitions, with neighboring blocks connected by shared glue matrices. Within each partition, an enrichment method uses its usual serial update, subject to the boundary environments $L_e$ and $R_e$. Its distributed implementation is therefore determined primarily by the method's treatment of the cuts. A boundary update must combine tensors from neighboring ranks, optimize across the shared glue matrix, and return tensors and environments consistent on both sides. The methods below share this real-space boundary structure, but differ in how they enrich the retained bond space.

\subsubsection*{Perturbation Techniques}

Distributed DMRG2 with noise and DMRG1c use the same two-site boundary construction. At a cut between partitions $p$ and $p+1$, partition $p$ forms the supercore $\Phi_{\partial}'=A_L'VA_R'$ from its last site tensor, the shared glue matrix, and the first site tensor received from partition $p+1$, as in \eqref{eq:boundary_merge}. This supercore is then used as the initial guess for a standard two-site optimization using the effective Hamiltonian formed from the environments on either side of the cut.

The boundary enrichment is expressed as a density-matrix perturbation of the optimized supercore. We diagonalize the perturbed density matrix and collect its retained eigenvectors in $Q$. Projecting onto this subspace gives
\begin{align}
    \widetilde{\Phi}_{\partial}
    = 
    Q Q^\dagger \Phi_{\partial}.
\end{align}
We then apply the inverse-SVD boundary split of Eq.~\eqref{eq:inverse_canonical_split} to $\widetilde{\Phi}_{\partial}$, obtaining the boundary tensors and updated glue matrix in the distributed mixed-canonical gauge. Thus, although DMRG2 with noise and DMRG1c differ in their interior updates, both use a perturbed two-site update at partition boundaries. In the symmetric boundary implementation, the density-matrix correction includes contributions constructed from both the left and right environments.

\subsubsection*{Distributed Strictly Single Site}

Within each partition, distributed DMRG3s uses the serial one-site subspace-expansion update of Section~\ref{sec:dmrg3s}. At a partition cut, we form the merged supercore $A_LVA_R$, optimize it, and denote the result by $\Phi_{\partial}$. Its retained cut space is selected using the perturbed density-matrix procedure described above. DMRG3s subspace expansion and density-matrix perturbation serve a closely related purpose. Both supply directions that may be missing from a one-site variational space. They need not, however, produce identical retained subspaces. The former appends expansion directions explicitly after a one-site optimization, whereas the latter incorporates correction terms into the density matrix before truncation.

This choice also permits the boundary correction to use information from both sides of the cut. A direct application of the usual one-site DMRG3s expansion at the meeting point of two independently sweeping partitions would require choosing which side supplies the expansion direction. The two-sided density-matrix correction avoids that directional choice in the construction of the boundary perturbation. Thus DMRG3s expansion is used on interior bonds, while partition cuts use a perturbative two-site update.

\subsubsection*{Distributed Controlled Bond Expansion}

Distributed CBE uses the serial CBE update on eligible interior bonds and the standard two-site solve at partition cuts. We do not perform CBE shrewd selection at a cut as the boundary problem is already represented by the boundary supercore formed from $A_L V A_R$ in the real-space parallelism framework. We also omit CBE expansion on the first and last interior bonds of each partition. At these bonds, shrewd selection would depend directly on $L_e$ or $R_e$, which are refreshed at boundary updates rather than continuously during the interior sweep. We therefore use a one-site optimization on these bonds and apply CBE expansion inside the partition.

We do note that the density matrix perturbation technique can be applied at the boundary similar to what is done in DMRG2 with noise, DMRG1c, and DMRG3s above. By default we do not add this perturbation to the distributed algorithm. In Section~\ref{sec:periodic_chain}, we consider a configuration with density-matrix perturbations in both the interior and boundary updates.

\subsubsection*{Distributed AMEn}

AMEn differs from the preceding methods because its enrichment direction is represented by a residual MPS $z$. We partition $z$ at the same cuts as $\psi$, but factor it independently, giving it a separate residual glue matrix $V^{(z)}$ at each cut. The mixed Hamiltonian and overlap environments, associated with $\langle z|H| \psi \rangle$ and $\langle z | \psi \rangle$, cross each cut through $V$ on the $\psi$ side and $(V^{(z)})^\dagger$ on the residual side. Each rank can then update its block of $z$ alongside its local AMEn sweep. For this method, $\psi$ and $z$ are obtained from a serial AMEn warmup before distribution.

The AMEn boundary update starts by optimizing the merged boundary tensor $A_L V A_R$, yielding $\Phi_{\partial}$. In place of a one-site AMEn enrichment, we form a projected two-site residual direction $\eta_{\partial}$ using the optimized supercore and the mixed environments on either side of the cut. We append this direction to the boundary supercore and factor the enriched tensor with the inverse SVD. We use the enriched tensor to select the retained cut space, but form the updated wave function by projecting the unenriched optimized supercore into that space. Zero-padding the neighboring tensor makes the enlarged representation consistent across the cut without adding $\eta_{\partial}$ directly to the physical state. The boundary environment is rebuilt from the resulting projection of the unenriched supercore.

We also update $z$ across the cut. A two-site residual block formed from the unenriched supercore and mixed environments is factored with an inverse SVD truncated to residual rank $r_z$. This yields new residual tensors and a new $V^{(z)}$. The mixed cut environments are then refreshed through the updated $V$ and $V^{(z)}$. The same distributed residual and boundary construction is used for DMRG2+AMEn, with the two-site interior update of Section~\ref{sec:hybrid-enrichment} in place of the one-site AMEn update.

Although the cut update keeps $z$ consistent across partitions, it does not make its local evolution equivalent to serial AMEn. Concurrent interior sweeps use mixed boundary environments last refreshed at a cut update. Moreover, as Stoudenmire and White note for real-space parallel DMRG \cite{stoudenmire2013pdmrg}, the energy estimates associated with different partitions need not agree during the parallel sweep. In distributed AMEn, these differing estimates also enter the local residual updates. As the number of partitions grows, these effects introduce more places where the enrichment direction can depart from one fitted against a single, current global state and energy. We examine the partition dependence of this construction in Section~\ref{sec:discussion}.

\subsection{Global Ritz correction}
\label{sec:global_ritz}

The partition dependence of residual-based enrichment motivates a correction performed after, rather than during, the concurrent local sweeps. In particular, partition-local AMEn evolves its residual using boundary environments and energy estimates that can differ across ranks. We therefore introduce a global Ritz correction that fits one distributed residual direction against the wave function produced by the completed parallel sweep. This does not eliminate the residual glue matrices or their truncation. Its distinguishing feature is that the residual fit and subsequent coarse-space update use a single current state and global energy across the full chain. In the cases studied here, particularly the periodic chain example in Section~\ref{sec:periodic_chain}, this correction suppresses the partition-dependent convergence difficulties observed with local residual enrichment.

Our construction combines ideas from the global residual enrichment in ALS(SD) \cite{dolgov2014amen,dolgov2014dmrg_amen} and the global coarse-space Rayleigh--Ritz minimization by Grigori and Hassan \cite{grigori2026dmrg}. As summarized in Algorithm~\ref{alg:global_ritz}, our global Ritz correction consists of a distributed residual construction followed by a two-dimensional Ritz projection over $\operatorname{span}\{\psi,z\}$.

\begin{algorithm}[!htbp]
\caption{Global Ritz correction after a parallel DMRG1c sweep.}
\label{alg:global_ritz}
\footnotesize
\begingroup
\renewcommand{\arraystretch}{1.05}
\begin{tabularx}{\linewidth}
  {@{}r@{\hspace{0.6em}}>{\raggedright\arraybackslash}X@{}}
  1:  & \textbf{Input:} Distributed $\psi,z,H$; cut glues 
    $V,V^{(z)}$; target rank $\chi$; baseline residual rank $r_z$.\\
  2:  & Compute the global energy
        $E=\langle\psi|H|\psi\rangle/\|\psi\|^2$.\\
  3:  & Build right residual environments across the ranks.\\
  4:  & \textbf{for} $p=0,\ldots,P-1$ (left to right) \textbf{do}\\
  5:  & \hspace*{0.8em}Update projected two-site residual blocks.\\
  6:  & \hspace*{0.8em}Apply bond-dependent rank caps and update
        $V^{(z)}$ at the right cut. \\
  7:  & \textbf{end for}\\
  8:  & Form normalized Ritz matrices $\widetilde H,\widetilde N$
        from distributed contractions.\\
  9:  & \textbf{if}
        $\lambda_{\min}(\widetilde N)\leq\epsilon_{\mathrm{cond}}$
        \textbf{then}\\
  10: & \hspace*{0.8em}\textbf{return} the pre-correction state.\\
  11: & \textbf{end if}\\
  12: & Solve $\widetilde Hc=\theta\widetilde Nc$ for the
        lowest Ritz pair.\\
  13: & Set $a=c_\psi/\|\psi\|$ and $b=c_z/\|z\|$.\\
  14: & Form $\widehat\psi=a\psi+bz$ by direct sums, with 
        $\widehat V =V \oplus V^{(z)}$. \\
  15: & Round $\widehat\psi$ to $\chi$; restore the gauge and
        rebuild the boundary environments.\\
  16: & Evaluate the rounded energy $E_{\mathrm{round}}$.\\
  17: & \textbf{if}
        $E_{\mathrm{round}}
        \leq E+\epsilon_{\mathrm{accept}}\max(1,|E|)$
        \textbf{then}\\
  18: & \hspace*{0.8em}\textbf{return} the rounded state and
        its environments.\\
  19: & \textbf{else}\\
  20: & \hspace*{0.8em}\textbf{return} the pre-correction state
        and its environments.\\
  21: & \textbf{end if}
\end{tabularx}
\endgroup
\end{algorithm}

Let $\psi$ be the distributed state after the partition-local sweeps, and let $E = \langle \psi |H| \psi \rangle / \langle \psi | \psi \rangle$. Starting from the distributed residual state $z$ retained from the previous correction, we fit $z \approx (H-E) \psi$ using projected two-site residual updates. A right-to-left pass constructs the residual Hamiltonian and overlap environments. A subsequent left-to-right pass updates the residual tensors, including the shared boundary residual glue matrices $V^{(z)}$ at MPI cuts. For an interior pair of sites, the projected tensor has the form
\begin{align}
    z^{\mathrm{loc}}_{i,i+1}
        = & Z_{L,i} H_i H_{i+1} \Phi_{i,i+1} Z_{R,i+2} \nonumber \\
        &-E\, ZX_{L,i} \Phi_{i,i+1} ZX_{R,i+2}, \label{eq:global_ritz_residual}
\end{align}
where
\begin{align}
    \Phi_{i,i+1} = A^{[i]} A^{[i+1]}.
\end{align}
At a partition boundary, $\Phi_{i,i+1}$ also includes the shared glue matrix connecting the two local blocks. SVD-based updates limit the residual bond dimensions without explicitly constructing the full residual at every correction. In the implementation used here, one global fitting pass is performed per correction. The requested residual rank $r_z$ sets a baseline, while individual bond caps may increase with the available sweep bond dimension. MPI-cut updates also apply a relative singular-value threshold. On a fresh run, the initial $z$ is obtained separately by forming and truncating $(H-E)\psi$ after the serial warmup.

We then evaluate the distributed Hamiltonian and overlap matrix elements
\begin{align}
    h_{\alpha\beta}=\langle \alpha | H | \beta \rangle, \qquad
    n_{\alpha\beta} = \langle \alpha | \beta \rangle, \nonumber \\
    \alpha,\beta\in\{\psi,z\}. \qquad
\end{align}
Writing $\widetilde h_{\alpha\beta} = h_{\alpha\beta} / (\|\alpha\|\|\beta\|)$ and $\widetilde n_{\psi z} = n_{\psi z} / (\|\psi\|\|z\|)$, the lowest Ritz pair satisfies
\begin{align}
    \begin{bmatrix}
        \widetilde h_{\psi\psi} & \widetilde h_{\psi z}\\
        \widetilde h_{\psi z}   & \widetilde h_{zz}
    \end{bmatrix}
    \begin{bmatrix}
        c_\psi\\c_z
    \end{bmatrix}
    = \theta
    \begin{bmatrix}
        1 & \widetilde n_{\psi z}\\
        \widetilde n_{\psi z} & 1
    \end{bmatrix}
    \begin{bmatrix}
        c_\psi\\c_z
    \end{bmatrix}.
\label{eq:global_ritz_2x2}
\end{align}
Here $\theta$ is the Ritz energy (the generalized eigenvalue), and $c=(c_\psi,c_z)^{\mathsf T}$ is its corresponding coefficient vector. We select the pair with the lowest $\theta$. The correction is skipped if the smallest eigenvalue of the normalized overlap matrix is no greater than $\epsilon_{\mathrm{cond}}$. Otherwise, the lowest generalized eigenvector gives $a = c_\psi / \|\psi\|$ and $b = c_z / \|z\|$, and hence the minimum-energy state in $\operatorname{span}\{\psi,z\}$ before rounding.

We form the exact distributed combination $\widehat{\psi} = a \psi + b z$ by direct sums of the site tensors. The coefficients are absorbed into the first site on rank~$0$; interior site tensors are block diagonal, while the first and last global sites provide the corresponding row and column blocks. At each MPI cut, the glue matrix is expanded consistently:
\begin{align}
    \widehat V = V \oplus V^{(z)}.
\end{align}
Thus no gathering of the full wave function is needed. The bond dimension of $\widehat \psi$ is bounded by the sum of the actual bond dimensions of $\psi$ and $z$.

Finally, distributed QR/SVD passes round $\widehat \psi$ to the target bond dimension $\chi$ and restore the alternating block mixed-canonical gauge required by the next local sweep. We rebuild the Hamiltonian boundary environments and evaluate the rounded energy $E_{\mathrm{round}}$. Because rounding can increase the energy, the candidate is accepted only if
\begin{align}
    E_{\mathrm{round}}
    \leq E+\epsilon_{\mathrm{accept}}\max(1,|E|).
    \label{eq:global_ritz_accept}
\end{align}
Otherwise, the pre-correction wave function and its boundary environments are retained. The fitted residual state remains available as the starting point for the next correction. Unless otherwise stated, we round to $\chi$.

\subsection{Performance Considerations}

In the original real-space parallel DMRG formulation \cite{stoudenmire2013pdmrg}, the $N$-site lattice is divided into $P$ equal-length blocks. For $P = 2$ this split is balanced by reflection symmetry. For $P > 2$, however, the two outermost ranks hold the small tensors of the bond-dimension ramp-up near the chain ends, while the interior ranks are saturated at $\chi_{\max}$ throughout. The outer ranks therefore finish their local sweeps early and sit idle at the synchronization barriers, an imbalance that grows with $\chi$ and $P$. Rather than shifting boundaries dynamically, \textit{e.g.}, \cite{chen2021dmrg_adaptive_bndry, zhai2021pdmrg}, we use a static heuristic based on the saturated MPS at $\chi_{\max}$. We precompute the maximum size of each site tensor, $\chi_{i-1} d \chi_i$, and place the partition boundaries so that each rank receives an approximately equal share of the cumulative tensor volume, subject to a minimum number of sites per rank\footnote{This floor is somewhat arbitrary. A larger floor can reduce the relative cost of boundary communication, at the expense of a less even distribution of the tensor volume. For the work presented herein, we set the floor to 2 sites.}. For DMRG2, this reduces the final-sweep time by 3--6\% relative to even partitioning (see \textit{e.g.}, Table~\ref{tab:perf_opt}). This heuristic works well for the systems studied here, though dynamic boundaries could be explored in future work. 

\begin{table*}[pos=tbp]
\centering
\caption{Effect of the partitioning strategy and boundary communication protocol for the two-site DMRG algorithm (DMRG2) on the wall-clock time for the cylindrical Heisenberg model in Appendix~\ref{sec:sw_lattice} at the final sweep iteration ($\chi=2000$). Times are normalized to the $P = 2$ run with asymmetric communication. Improvements are the relative reduction in time, and Total compares even partitions with asymmetric communication against balanced partitions with symmetric communication. At $P = 2$ the even partition is already balanced by reflection symmetry. All runs use one MPI rank
(partition) per Perlmutter CPU node with 128 BLAS threads per rank.}
\label{tab:perf_opt}
\begin{tabular}{r ccc ccc c}
\toprule
 & \multicolumn{3}{c}{Partitioning} & \multicolumn{3}{c}{Communication} & Total \\
\cmidrule(lr){2-4} \cmidrule(lr){5-7} \cmidrule(lr){8-8}
$P$ & Even & Balanced & Impr.\ (\%) & Asym. & Sym. & Impr.\ (\%) & Impr.\ (\%) \\
\midrule
 2 & 1.000 & 1.000 & 0.0 & 1.000 & 0.931 & 7.3  & 7.3  \\
 4 & 0.611 & 0.590 & 3.3 & 0.590 & 0.567 & 3.9  & 7.1  \\
 8 & 0.355 & 0.335 & 5.7 & 0.335 & 0.312 & 6.7  & 12.0 \\
16 & 0.211 & 0.201 & 4.9 & 0.201 & 0.174 & 13.6 & 17.8 \\
32 & 0.138 & 0.133 & 4.1 & 0.133 & 0.113 & 14.6 & 18.1 \\
\bottomrule
\end{tabular}
\end{table*}

\begin{figure*}[pos=tbp]
    \centering
    \includegraphics[width=0.95\linewidth]{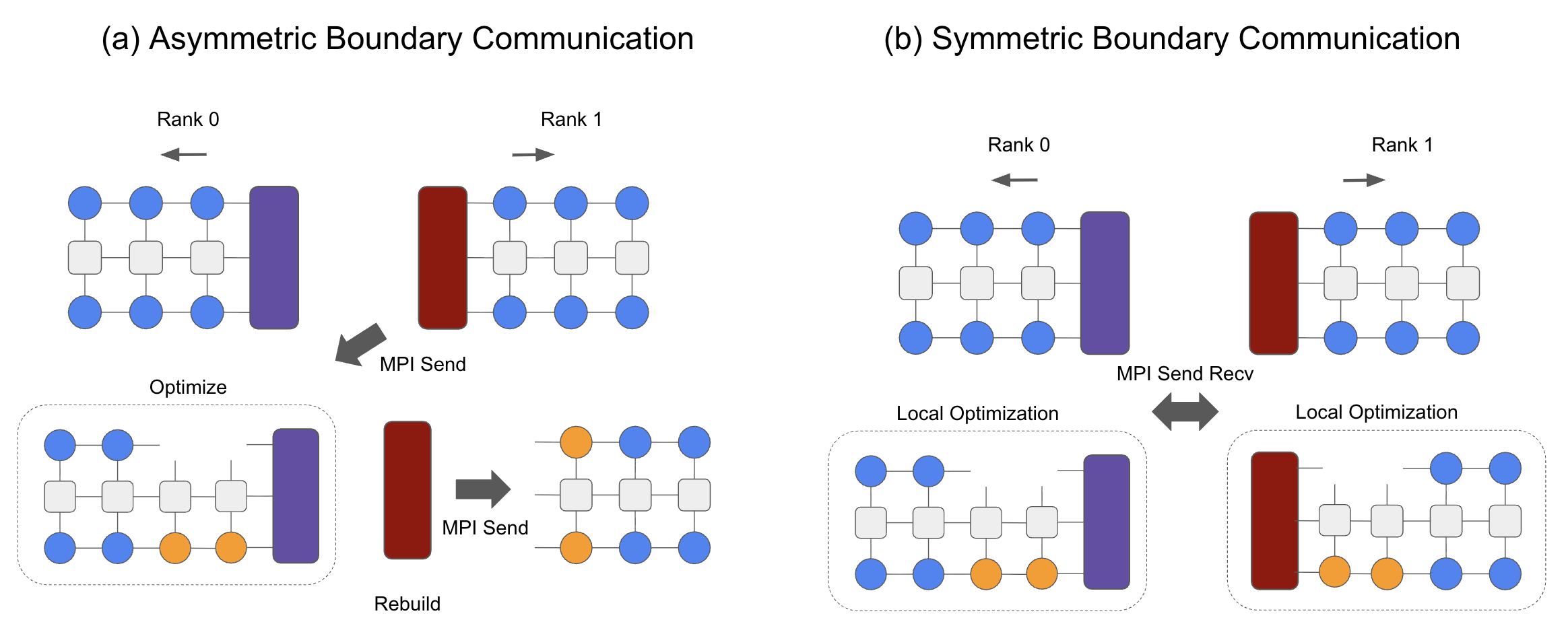}
    \caption{Comparison of the asymmetric and symmetric inter-rank boundary communication protocols.}
    \label{fig:comm_comp}
\end{figure*}

In the formulation of Stoudenmire and White \cite{stoudenmire2013pdmrg}, neighboring ranks update their shared boundary by solving the two-site eigenvalue problem and performing the factorization on the left rank. The updated right site tensor and glue matrix $V$ are then sent back to the right rank, and each rank rebuilds its own environment. In this asymmetric pattern, the right rank is idle during the boundary optimization, and the resulting load imbalance may become more pronounced as the number of partitions increases or as the boundary work grows, \textit{e.g.}, at large bond dimensions or when using subspace enrichment. To remove this imbalance, we introduce a symmetric protocol in which both ranks exchange their boundary site tensors, glue matrices, and environments in a single \texttt{MPI\_Sendrecv} call and then solve the same boundary eigenvalue problem and SVD independently, see Figure~\ref{fig:comm_comp}. This eliminates the second communication round and the associated idle time at the cost of duplicated boundary work\footnote{This assumes both ranks produce identical results from identical inputs. Non-deterministic operations (\textit{e.g.}, multithreaded reductions, randomized eigensolver initial vectors, or SVD sign ambiguities) could cause the two copies to diverge. In all of the tests performed herein, both ranks yielded identical results.}. The reduction in final-sweep time is 4--8\% for $P \le 8$ and rises to 14--15\% at $P = 16$ and $32$ as shows in Table~\ref{tab:perf_opt}, consistent with the boundary update accounting for a larger share of each rank's sweep as the blocks shrink. Combined with balanced partitions, the final-sweep time is reduced by 18\% at $P = 16$ and $32$. As both ranks hold the full two-site boundary tensor, the symmetric protocol also simplifies the implementation of two-sided boundary subspace enrichment.

The final modification we implement is adaptive control of the number of inner sweeps. Independent updates on each partition break the strict variational structure of serial DMRG, which can cause non-monotonic convergence and numerical instabilities as $P$ grows. Because each glue matrix $V$ contains the inverse singular values of its boundary bond, any mismatch between the independently rotated bases of neighboring blocks is amplified, particularly through the smallest singular values, and the distributed MPS becomes a poor representation of the true canonical form. The standard remedy \cite{stoudenmire2013pdmrg, zhai2021pdmrg, zhai2023block2} is to perform additional sweeps at fixed bond dimension, allowing neighboring blocks to relax into mutually consistent bases. Rather than prescribing a fixed number of inner sweeps, we repeat the sweep at fixed $\chi$ until $\bigl|\,\|\psi\| - 1\bigr| < \epsilon_{\mathrm{norm}}$, up to a user-specified maximum number of iterations. For the work herein, we use a tolerance of $\epsilon_{\mathrm{norm}} = 10^{-3}$ and set the maximum number of iterations to $5$. This adaptive mechanism is particularly important for the stability of the periodic chain in Section~\ref{sec:periodic_chain}. For the Heisenberg lattice problems in Section~\ref{sec:tri_lattice} and in Appendix~\ref{sec:sw_lattice}, the additional sweeps are typically triggered only during the first few sweeps, and only at larger numbers of partitions.
 
\section{Results and discussion}
\label{sec:discussion}
\begin{figure*}[pos=tbp]
    \centering
    \includegraphics[width=0.98\linewidth]{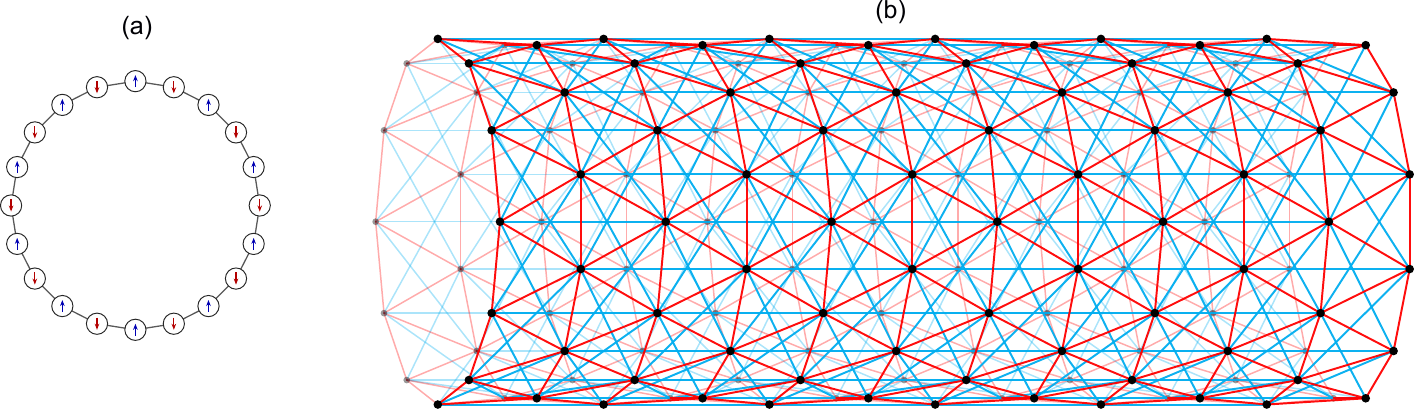}
    \caption{\textbf{Schematics of the two quantum Hamiltonians that we evaluate our distributed DMRG methods on.} Panel a is the simplest case, a 1D isotropic antiferromagnetic Heisenberg model with 20 spins (we use $100$ spins in the reported computations). 
    Panel b renders the triangle J1-J2 Heisenberg model ($12\times 12$ sites) with cylindrical boundaries. Blue encodes $J_2$ weak antiferromagnetic next-nearest-neighbor coupling (which we set to $0.125$) and red denotes strong nearest neighbor antiferromagnetic coupling ($J_1=1$). In both panels the nodes represent a single spin $\mathbf{S}_i = (S_i^x,S_i^y,S_i^z)$. In panel (a) the staggered spins schematically represent the expected typical, low-temperature, ordering due to the antiferromagnetic coupling between neighboring spins. }
    \label{fig:model_diagrams}
\end{figure*}

All simulations were performed on NERSC’s Perlmutter supercomputer,\footnote{\url{https://docs.nersc.gov/systems/perlmutter/architecture/}} an HPE Cray EX system. Perlmutter provides both CPU-only and GPU-accelerated partitions, the latter equipped with NVIDIA A100 GPUs. As GPU support is left for future work, all simulations in this study used the CPU-only partition. Each compute node contains two 64-core AMD EPYC 7763 processors (128 cores total) @ 2.45 GHz and 512~GB of DDR4 memory. The nodes are interconnected with HPE Slingshot 11. In the following sections we report extensive DMRG calculations on various quantum Hamiltonian models, which are summarized in Fig.~\ref{fig:model_diagrams}. 

\subsection{1D Periodic Chain}
\label{sec:periodic_chain}

We begin our discussion with the one-dimensional periodic $S=1$ Heisenberg chain used by White \cite{white2005dmrg1c} and later by Dolgov and Savostyanov \cite{dolgov2014dmrg_amen}. The purpose of this example is to explore convergence behavior and how the various subspace enrichment methods behave when a long-range interaction causes standard two-site DMRG to exhibit prolonged plateaus. Following White \cite{white2005dmrg1c}, we consider a chain of $N=100$ spin-$1$ sites ($d=3$) governed by the Hamiltonian
\begin{align}
    H = \sum_{j=1}^{N} \mathbf{S}_j \cdot \mathbf{S}_{j+1}
    \label{eq:heisenberg_chain}
\end{align}
where $\mathbf{S}_{N+1} \equiv \mathbf{S}_1$ enforces periodic boundary conditions. Rather than folding the ring into a two-leg ladder, we retain a standard open MPS topology and implement the periodic link directly as a long-range coupling between the first and last sites. Because the periodic bond connects the two ends of the open MPS ordering, the initial state and local updates may fail to develop its associated correlations, leading to convergence plateaus at lower bond dimension. For this problem, we do not enforce explicit quantum number conservation on the MPS tensors and initialize the wave function as a random MPS of bond dimension $\chi_0 = 50$ seeded around a staggered N\'eel state.

\begin{figure*}[pos=tbp]
    \centering
    \includegraphics[width=0.95\linewidth]{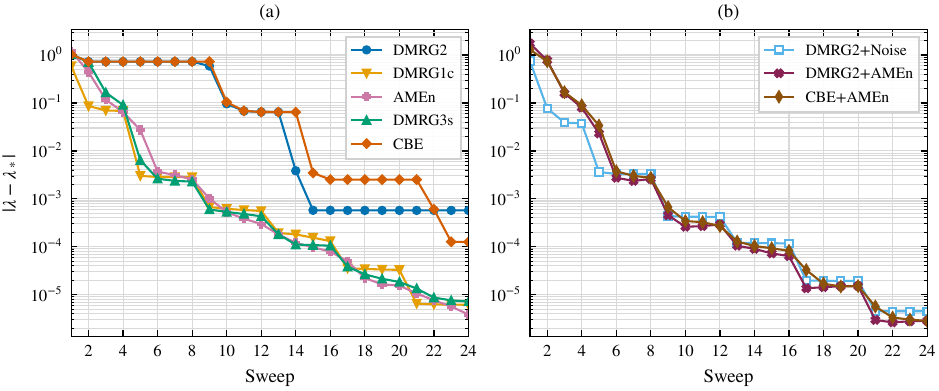}
    \caption{Per-sweep convergence comparison of the standard serial methods (DMRG2, DMRG1c, AMEn, DMRG3s, and CBE) and the hybrid serial methods (DMRG2+Noise, DMRG2+AMEn, and CBE+AMEn) for the 1D $S=1$ Heisenberg spin chain ($N=100$) with periodic boundary conditions, replicating the benchmark from White \cite{white2005dmrg1c} and Dolgov and Savostyanov \cite{dolgov2014dmrg_amen}. Here, $\lambda_* = -140.148 \ 403 \ 903 \ 92$ is the reference value from White \cite{white2005dmrg1c}.}
    \label{fig:1D-chain-serial-convergence}
\end{figure*}

We run the algorithms for $24$ sweeps following the rank schedule of White \cite{white2005dmrg1c}, where the maximum bond dimension is increased every four sweeps using the sequence $\chi \in \{50, 100, 200, 300, 400, 600\}$. In addition to the max bond dimension truncation, we also set a truncation cutoff $\epsilon = 10^{-16}$. For the AMEn-based methods, we set the maximum bond dimension of the residual MPS to $r_z = 25$ and note that this deviates from the procedure of Dolgov and Savostyanov \cite{dolgov2014dmrg_amen}. However, even though we use a smaller residual for this example, we do see good agreement in the convergence behavior and timing for AMEn compared with the results of Dolgov and Savostyanov as shown in Figure~\ref{fig:1D-chain-serial-convergence}. For the distributed implementations, we use $5$ warm up sweeps with the serial DMRG2 algorithm or using AMEn for the distributed AMEn-based methods\footnote{This choice changes the starting MPS and energy for the AMEn-based distributed algorithms, but it allows use to directly use the residual from the warm up rather than re-computing it.} and set the pseudo-inverse cutoff to $\nu=10^{-12}$. Finally, we use $64$ BLAS threads per node and assign a single MPI rank for each partition, $P$, and use a single compute node per MPI rank for the distributed algorithms.

\begin{figure*}[pos=tbp]
    \centering
    \includegraphics[width=0.95\linewidth]{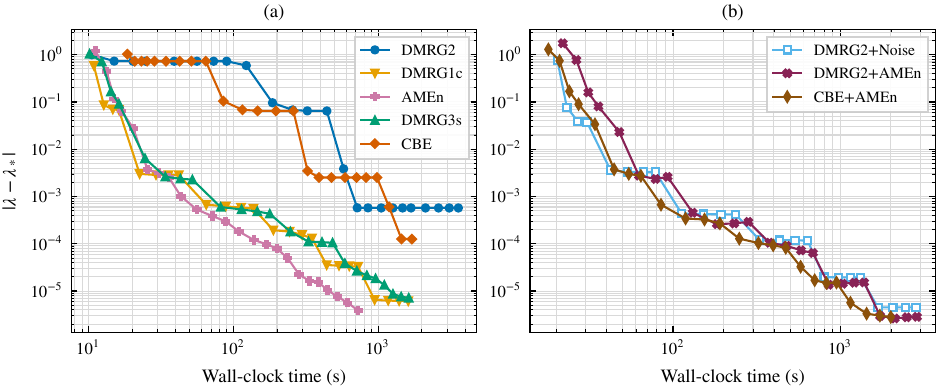}
    \caption{Timing comparison of the standard serial methods (DMRG2, DMRG1c, AMEn, DMRG3s, and CBE) and the hybrid serial methods (DMRG2+Noise, DMRG2+AMEn, and CBE+AMEn) for the 1D $S=1$ Heisenberg spin chain ($N=100$) with periodic boundary conditions, replicating the benchmark from White \cite{white2005dmrg1c} and Dolgov and Savostyanov \cite{dolgov2014dmrg_amen}. Here, $\lambda_* = -140.148 \ 403 \ 903 \ 92$ is the reference value from White \cite{white2005dmrg1c}.}
    \label{fig:1D-chain-serial-timing}
\end{figure*}

In Figure~\ref{fig:1D-chain-serial-convergence}, we show the per-sweep convergence for this example using the standard methods (DMRG2, DMRG1c, AMEn, DMRG3s, and CBE) and also the hybrid variations of these algorithms (DMRG2+Noise, DMRG2+AMEn, and CBE+AMEn). In Figure~\ref{fig:1D-chain-serial-timing} we report the corresponding wall-clock for each of the serial algorithms. The performance of DMRG2, DMRG1c, and AMEn closely follow the results presented by White \cite{white2005dmrg1c} and Dolgov and Savostyanov \cite{dolgov2014dmrg_amen}. DMRG2 exhibits prolonged plateaus at each bond dimension step, whereas DMRG1c and AMEn continue lowering the energy from sweep to sweep. The DMRG3s and CBE algorithms yield the expected behavior with DMRG3s closely following DMRG1c and CBE following DMRG2. Both DMRG3s and CBE show a noticeable decrease in the wall-clock time relative to DMRG2. For the hybrid variants, we see the DMRG2 with noise, DMRG2 with AMEn, and CBE with AMEn all converge to slightly lower energies than their counterparts over the fixed rank schedule, but this comes at a higher cost than the standard one-site methods. 

\begin{figure*}[pos=tb]
    \centering
    \includegraphics[width=0.32\linewidth]{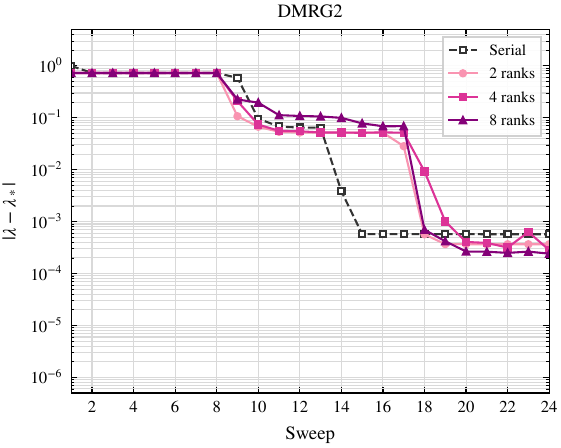}
    \hfill
    \includegraphics[width=0.32\linewidth]{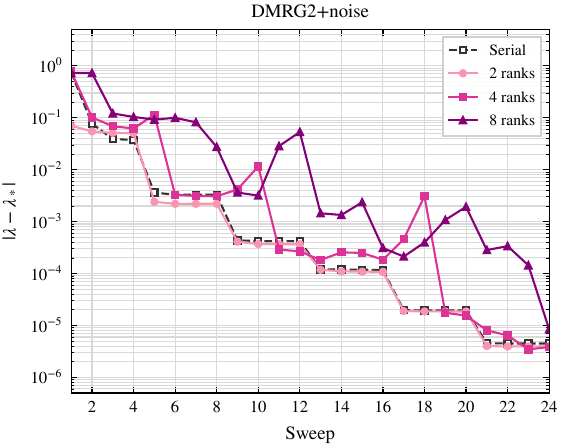}
    \hfill
    \includegraphics[width=0.32\linewidth]{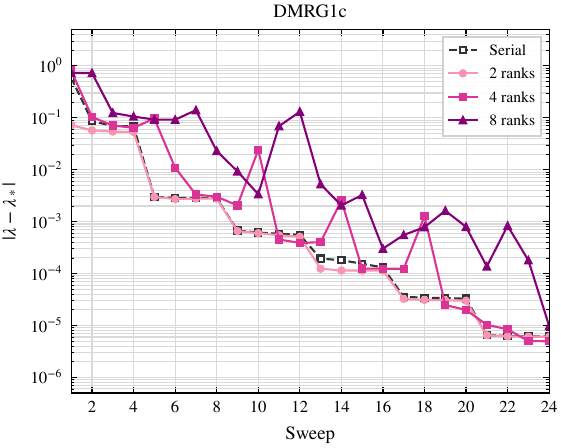}
    \\
    \includegraphics[width=0.32\linewidth]{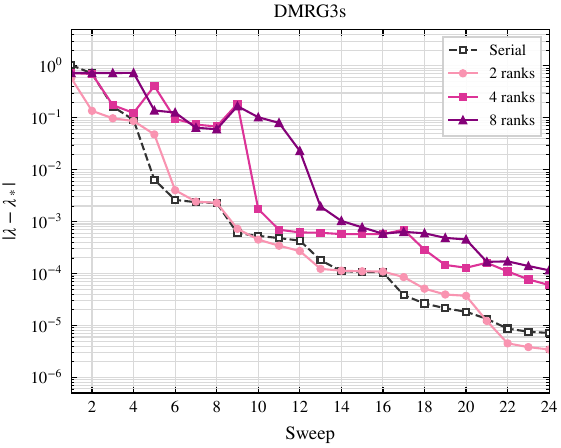}
    \hfill
    \includegraphics[width=0.32\linewidth]{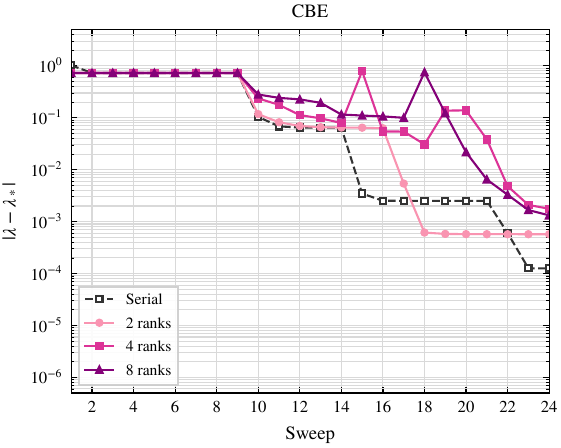}
    \hfill
    \includegraphics[width=0.32\linewidth]{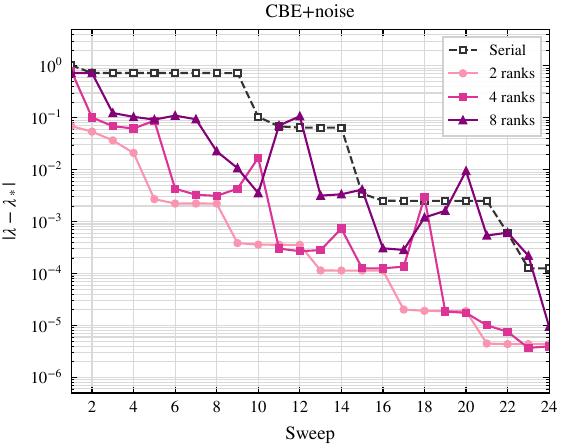}
    \\
    \includegraphics[width=0.32\linewidth]{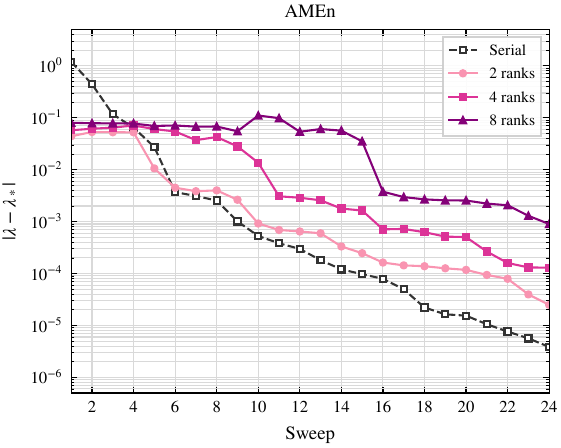}
    \hfill
    \includegraphics[width=0.32\linewidth]{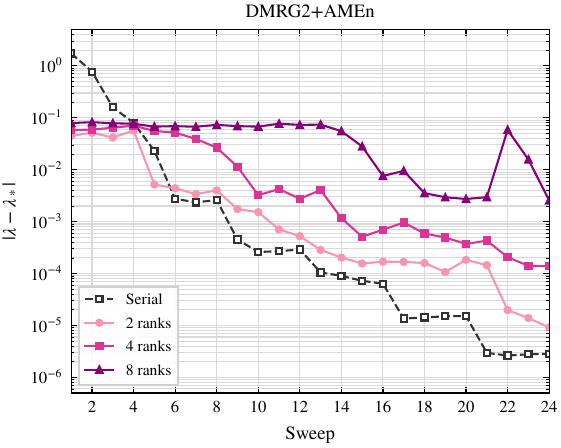}
    \hfill
    \includegraphics[width=0.32\linewidth]{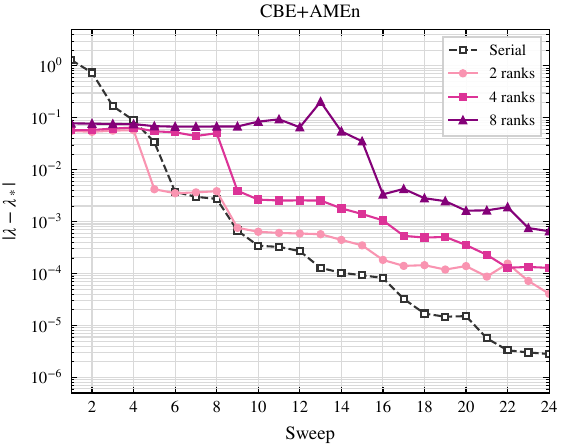}
    \\
    \caption{Convergence per sweep of the ground-state energy for the 1D $S=1$ Heisenberg chain ($N=100$) with periodic boundary conditions across the serial baseline and distributed runs with $P \in \{2, 4, 8\}$ MPI ranks. Panels show, from left to right and top to bottom: DMRG2, DMRG2+Noise, DMRG1c \cite{white2005dmrg1c}, DMRG3s \cite{hubig2015dmrg3s}, CBE \cite{gleis2023dmrgcbe}, CBE+Noise, AMEn \cite{dolgov2014dmrg_amen}, DMRG2+AMEn, and CBE+AMEn. Here, $\lambda_* = -140.148 \ 403 \ 903 \ 92$ is the reference value from White \cite{white2005dmrg1c}. Note, AMEn-based methods use AMEn for the serial warm up resulting in a lower starting energy.}
    \label{fig:1d-chain-mpi-convergence}
\end{figure*}

Next, we turn to the distributed implementations of these algorithms and partition the periodic chain across $P \in \{2, 4, 8\}$ MPI ranks using the real-space parallel framework. In Figure~\ref{fig:1d-chain-mpi-convergence}, we present the per-sweep convergence results for each of the distributed implementations. In the top two rows of Figure~\ref{fig:1d-chain-mpi-convergence}, we compare the convergence results of the non-AMEn methods. Starting with DMRG2, we see similar behavior as the serial version with the method exhibiting extended convergence plateaus. The distributed algorithm, however, takes longer to break out of these plateaus after the max bond dimension is increased. This is somewhat expected and consistent with slower propagation of updates across partition boundaries. When the density matrix perturbation is added to the algorithm (DMRG2+noise), we see highly oscillatory behavior as the number of ranks increase in the per-sweep convergence. A similar effect is apparent for DMRG1c, DMRG3s, and CBE+noise as these methods all introduce additional variational directions, although their enrichment mechanisms differ. We note that during our testing, adjusting the truncation thresholds for the SVD and the pseudo-inverse can stabilize these oscillations somewhat. However, increasing the threshold does limit the impact of the perturbative noise on convergence. In exploratory tests, increasing the pseudo-inverse cutoff to $\nu=10^{-6}$ suppressed the oscillations but also led several perturbatively enriched runs to stagnate. Given this tradeoff, a possible solution is to apply an adaptive truncation strategy. However, this idea was not sufficiently explored herein. 

\begin{figure*}[pos=tb]
    \centering
    \includegraphics[width=0.47\linewidth]{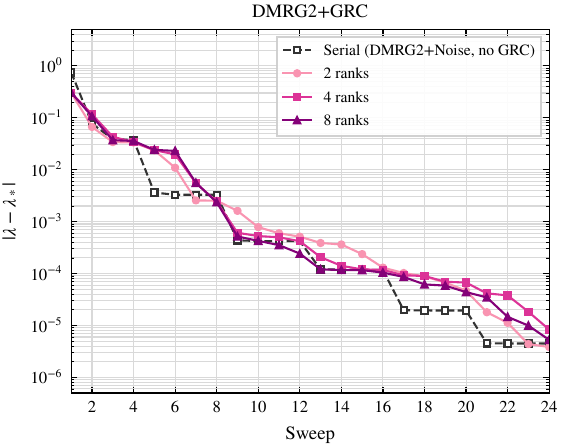}
    \hfill
    \includegraphics[width=0.47\linewidth]{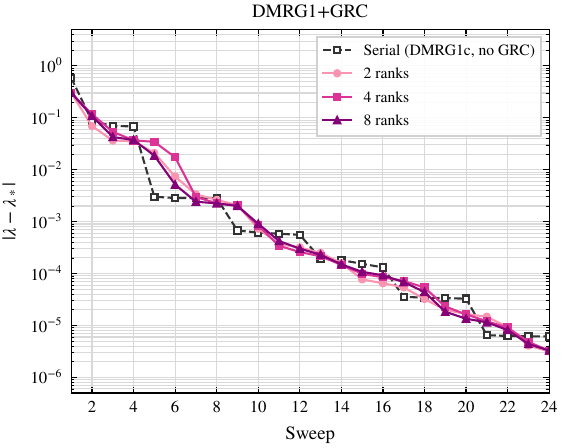}
    \caption{Convergence per sweep of the ground-state energy for the 1D $S=1$ Heisenberg chain ($N=100$) with periodic boundary conditions using distributed DMRG2 (left) and DMRG1 (right) with the global Ritz correction across $P \in \{2, 4, 8\}$ MPI ranks. Serial baselines correspond to DMRG2+Noise for DMRG2+GRC and DMRG1c for DMRG1+GRC.}
    \label{fig:chain_ritz_correction_results}
\end{figure*}

In the bottom row of Figure~\ref{fig:1d-chain-mpi-convergence}, we compare the per-sweep convergence of the AMEn-based approaches. With $P=2$, we see good agreement between the distributed and serial algorithms. However, as the number of partitions increases, the AMEn-based methods lose much of their effectiveness. Indeed, for DMRG2+AMEn, the 8-rank convergence is worse than that of the standard, non-enriched algorithm. This suggests that the distributed AMEn-based enrichment, as implemented here, can degrade convergence as partition count increases. This is the primary motivation for the global Ritz correction. In Figure~\ref{fig:chain_ritz_correction_results}, we present the per-sweep convergence of the global Ritz correction using serial DMRG2+noise and DMRG1c as baselines, showing that it substantially reduces the partition-dependent degradation and restores comparatively smooth convergence.

\begin{figure*}
    \centering
    \includegraphics[width=0.95\linewidth]{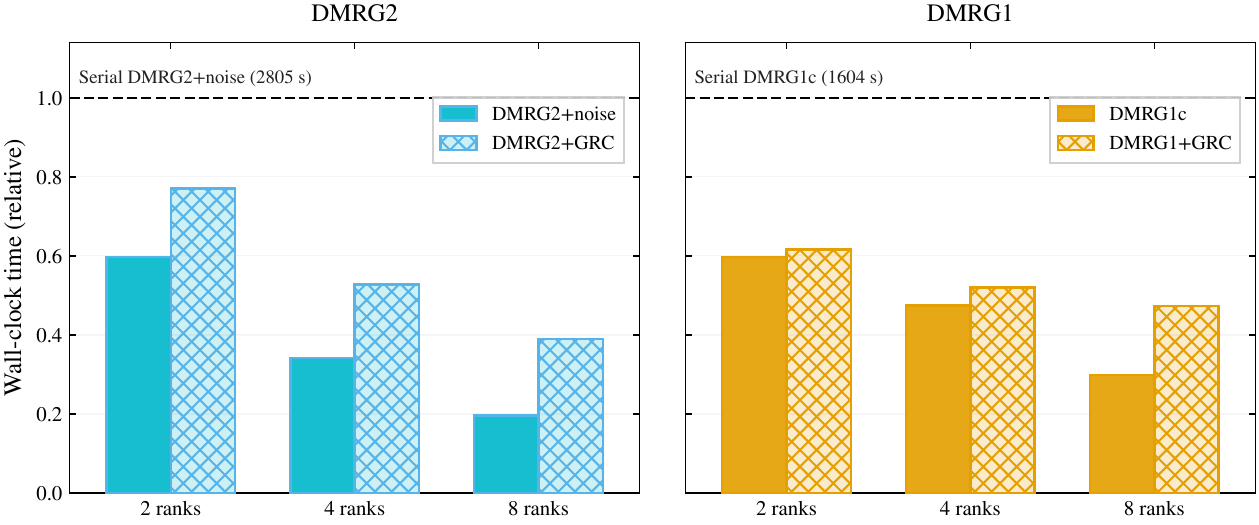}
    \caption{Relative total wall-clock time excluding the serial warm-up and first sweep (JIT compilation) for the periodic 1D $S = 1$ Heisenberg chain ($N = 100$) across $P \in \{2, 4, 8\}$ MPI ranks, comparing distributed DMRG2+noise (left) and DMRG1C (right) (solid bars) against the global Ritz correction counterparts. Times in each panel are normalized to the respective serial baseline (dashed line).}
    \label{fig:chain_grc_relative_time}
\end{figure*}

While the global Ritz correction serves as an effective fix for AMEn-style steepest-descent enrichment in the distributed setting, it does incur non-negligible computational overhead. In Figure~\ref{fig:chain_grc_relative_time}, we compare the relative wall-clock times of the global Ritz correction against their standard distributed counterparts. We note that this particular example is capped at a relatively small bond dimension ($\chi = 600$), where the entire problem can easily be simulated on a single Perlmutter compute node and we do not expect ideal strong-scaling behavior. Nevertheless, we observe a clear tapering of the achievable speedup when using the global Ritz correction, consistent with the serial global-correction step. Consequently, although the global Ritz correction substantially suppresses the distributed AMEn-like convergence degradation in this benchmark, its practical utility is currently constrained by this overhead. In principle, the cost may be better amortized by keeping the Ritz rank small relative to MPS bond dimensions, or by applying the correction selectively rather than at every sweep. We have not systematically explored these strategies here and leave further optimization of the global Ritz correction to future work.

\subsection{Triangular-Lattice Heisenberg Model}
\label{sec:tri_lattice}

Next, we consider the $S=1/2$ $J_1$--$J_2$ Heisenberg model on a triangular lattice. This example is a stress test of the distributed algorithms on a geometrically frustrated system with competing interactions and more rapid entanglement growth compared to the periodic 1D chain. We define the model on an $N_x \times N_y$ triangular lattice wrapped on a cylinder, periodic along $y$ and open along $x$, with Hamiltonian
\begin{align}
    H = J_1 \sum_{\langle i, j \rangle} \mathbf{S}_i \cdot \mathbf{S}_j + J_2 \sum_{\langle\langle i, j \rangle\rangle} \mathbf{S}_i \cdot \mathbf{S}_j,
\label{eq:tri_j1j2}
\end{align}
where $\langle i, j \rangle$ and $\langle\langle i, j \rangle\rangle$ denote nearest-neighbor  of distance $1$ in lattice units, and next-nearest-neighbor with distance $\sqrt{3}$, respectively, evaluated using the minimum-image convention around the cylinder circumference. This geometry produces $N_y(3N_x - 2)$ nearest-neighbor bonds with coupling $J_1 = 1$ and $N_y(3N_x - 4)$ next-nearest-neighbor bonds with coupling $J_2 = 0.125$, which lies in the strongly frustrated regime with intriguing spin liquid-like properties which are actively being studied~\cite{PhysRevB.93.144411}.

We study a $12 \times 12$ cylinder ($N = 144$). We map the two-dimensional coordinates to a one-dimensional chain in column-major order, conserve total $S^z$, and initialize each calculation from a random MPS of bond dimension $\chi_0 = 10$ seeded on a staggered spin state. The distributed calculations begin with $5$ serial warmup sweeps at $\chi_0 = 10$. All calculations use a truncation cutoff of $\epsilon = 10^{-12}$ and impose the same maximum bond dimension schedule, a $22$-point logarithmic ramp from $\chi = 10$ to $\chi = 7{,}516$. We then allow the methods to saturate at $\chi = 7{,}516$ for 2 additional sweeps. Each serial run executes on a single Perlmutter CPU node until it either completes the schedule or exhausts the node's memory. Both the serial and distributed runs use $128$ BLAS threads per rank. For distributed examples, we subject each method to a wall-clock limit of $24$ hours.

The bond dimension schedule for this problem is chosen to extend beyond what a single node can hold in memory. This example probes the regime in which distributed calculations are needed. At these limits none of the methods are converged, and we use this example as a stress test to compare their behavior rather than to assess final accuracy. We measure energies against the infinite-lattice PEPS estimate of Ma \textit{et al}.~\cite{ma2026investigation}. Because the systems differ in size and boundary conditions, their energy difference need not vanish even if the finite-cylinder calculation is converged.

Beginning with the serial methods, Table~\ref{tab:tri-serial} reports the maximum bond dimension reached for each of the methods before encountering an Out-Of-Memory (OOM) error. DMRG1c, DMRG3s, and CBE reached the largest max bond dimension, consistent with scaling arguments by White \cite{white2005dmrg1c}, Hubig \textit{et al.} \cite{hubig2015dmrg3s}, and Gleis \textit{et al.} \cite{gleis2023dmrgcbe}. For serial AMEn, residual-MPS rank is the primary mechanism for growing the state’s bond dimension. With $r_z$ chosen to reach each scheduled cap, AMEn completes sweep 20 before encountering OOM during the next sweep, similar to DMRG2. Capping $r_z$ at 500 reduces residual-MPS memory use and permits an attained MPS bond dimension of 4,918, but also changes the rank-growth trajectory. Thus, this memory comparison depends on the chosen enrichment parameters.

\begin{table}[t]
\centering
\caption{Termination of the serial runs on the $12\times 12$ triangular cylinder. Sweep is the final completed sweep before termination as a result of an out-of-memory (OOM) error during the following sweep. The Max Bond is the largest bond dimension the MPS attained (prior to OOM). Here, AMEn$^*$ represents AMEn where the maximum kickrank allowed is 500, which slows the per-sweep rank growth of the method, but reduces the size of the residual MPS.}
\label{tab:tri-serial}
\begin{tabular}{lcc}
\hline
Method & Sweep & Max Bond\\
\hline
DMRG2       & 20 & 4000 \\
DMRG1c      & 21 & 5483 \\
DMRG3s      & 21 & 5483 \\
CBE         & 20 & 5483 \\
AMEn        & 20 & 4000 \\
AMEn$^*$    & 20 & 4918 \\
\hline
DMRG2+Noise & 20 & 4000 \\
DMRG2+AMEn  & 20 & 4000 \\
CBE+AMEn    & 21 & 4561 \\
\hline
\end{tabular}
\end{table}

\begin{figure*}[pos=tbp]
    \centering
    \includegraphics[width=0.95\linewidth]{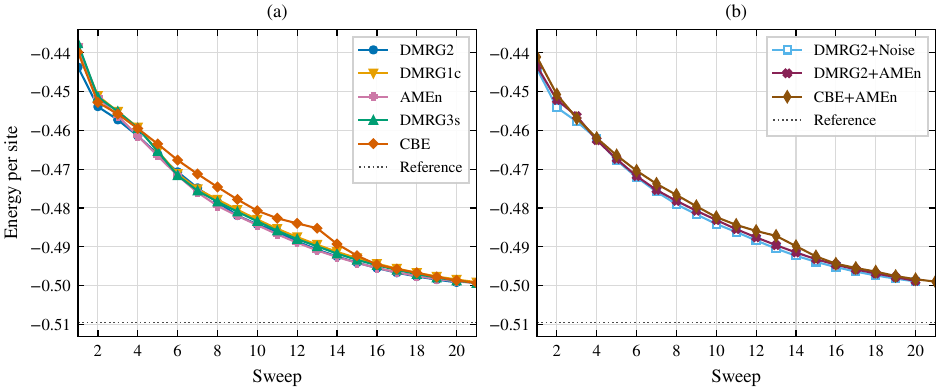}
    \caption{Per-sweep convergence comparison of the standard serial methods (DMRG2, DMRG1c, AMEn, DMRG3s, and CBE) and the hybrid serial methods (DMRG2+Noise, DMRG2+AMEn, and CBE+AMEn) for the $12 \times 12$ triangular lattice. Here, the reference value is taken from the infinite-lattice PEPS estimate of Ma et al.~\cite{ma2026investigation} and the difference between the plotted finite-cylinder energy and the thermodynamic-limit PEPS reference need not vanish.}
    \label{fig:tri-lattice-serial}
\end{figure*}

\begin{figure*}[pos=tbp]
    \centering
    \includegraphics[width=0.95\linewidth]{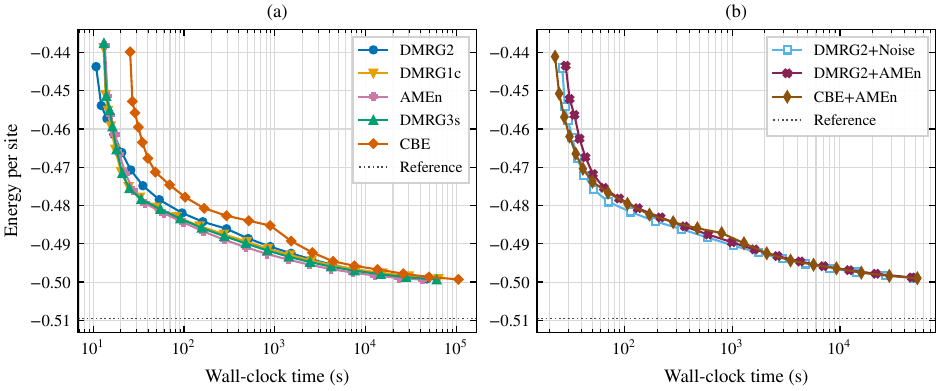}
    \caption{Timing comparison of the standard serial methods (DMRG2, DMRG1c, AMEn, DMRG3s, and CBE) and the hybrid serial methods (DMRG2+Noise, DMRG2+AMEn, and CBE+AMEn) for the $12 \times 12$ triangular lattice. Here, the reference value is taken from the infinite-lattice PEPS estimate of Ma et al.~\cite{ma2026investigation} and the difference between the plotted finite-cylinder energy and the thermodynamic-limit PEPS reference need not vanish.}
    \label{fig:tri-lattice-serial-timing}
\end{figure*}

In Figure~\ref{fig:tri-lattice-serial}, we show the per-sweep convergence for each of the serial (left) and hybrid methods (right). For this example, we see that the methods generally follow the same per-sweep convergence behavior with some small deviations present for CBE between sweeps 4 and 16. However, by sweep 20, the per-site energy for CBE is approximately the same as the other methods tested. In Figure~\ref{fig:tri-lattice-serial-timing}, we show the corresponding wall-clock time for each of the methods.

Serial AMEn remains competitive on this cylinder, but does not exhibit the clear advantage it has on the periodic chain. One possible explanation is that the cylinder requires rank growth across many cuts and competing correlations, rather than recovery of a relatively specific missing correlation. Under a limited bond dimension, directions generated from an approximate residual need not be the most effective allocation of additional rank. Two-site DMRG instead optimizes a local two-site tensor before truncation. Other enrichment methods introduce additional directions by different approximations. The present energy curves are consistent with this explanation but do not directly resolve which Schmidt directions each method selects.

\begin{figure*}[pos=tb]
    \centering
    \includegraphics[width=0.32\linewidth]{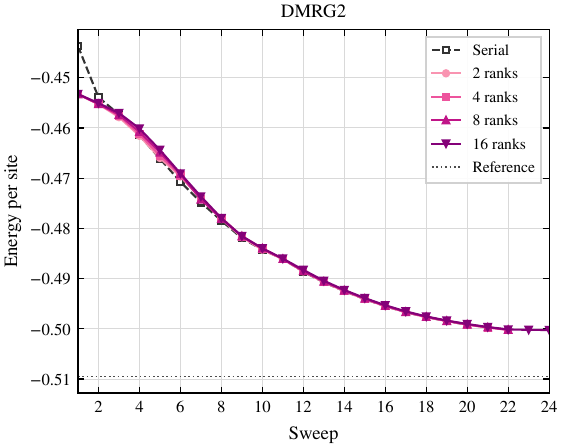}
    \hfill
    \includegraphics[width=0.32\linewidth]{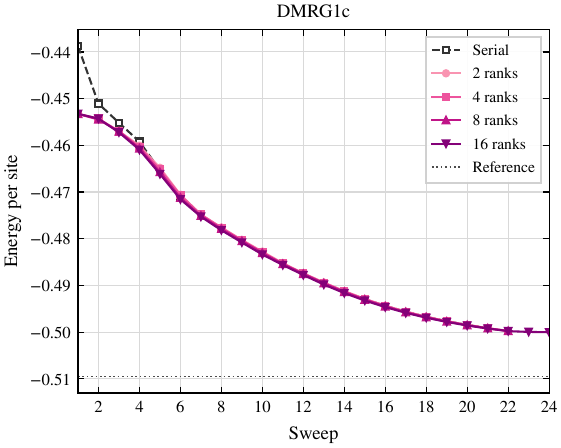}
    \hfill
    \includegraphics[width=0.32\linewidth]{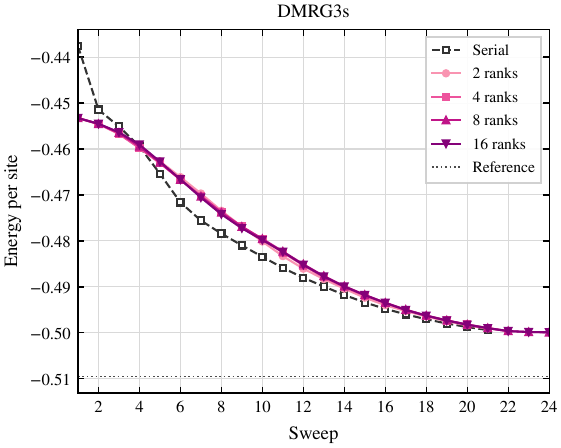}
    \\
    \includegraphics[width=0.32\linewidth]{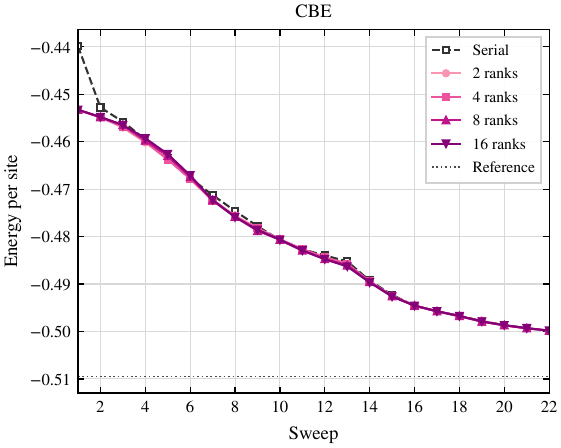}
    \hfill
    \includegraphics[width=0.32\linewidth]{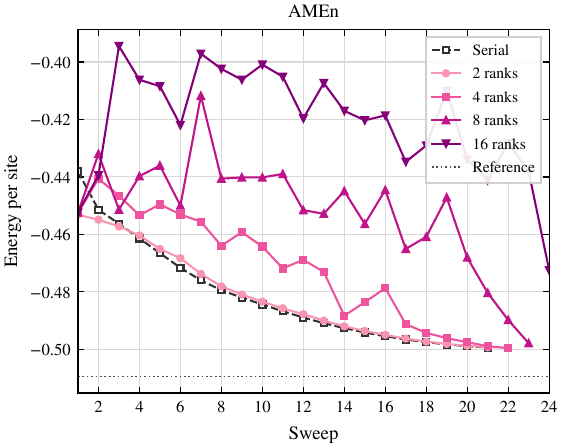}
    \hfill
    \includegraphics[width=0.32\linewidth]{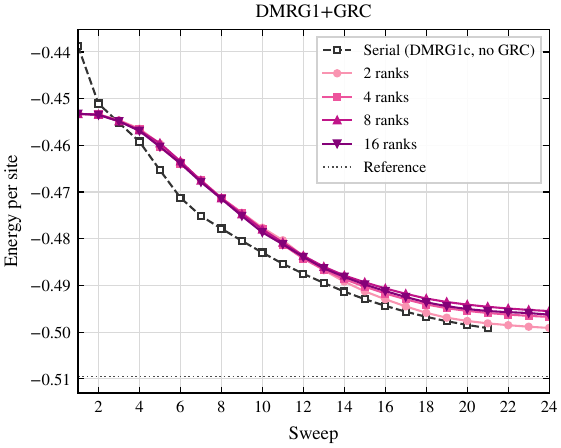}
    \\
    \caption{Convergence per sweep of the ground-state energy for the triangular Heisenberg model on a $12 \times 12$ lattice across the serial baseline and distributed runs with $P \in \{2, 4, 8, 16\}$ MPI ranks. Panels show, from left to right and top to bottom: DMRG2, DMRG1c \cite{white2005dmrg1c}, DMRG3s \cite{hubig2015dmrg3s}, CBE \cite{gleis2023dmrgcbe}, AMEn \cite{dolgov2014dmrg_amen}, and DMRG1+GRC. Here, the reference value is taken from the infinite-lattice PEPS estimate of Ma et al.~\cite{ma2026investigation} and the difference between the plotted finite-cylinder energy and the thermodynamic-limit PEPS reference need not vanish.}
    \label{fig:lattice_mpi_results}
\end{figure*}

Next, we focus on the distributed implementations of the algorithms and restrict our study to a subset of the methods. In particular, we compare the per-sweep convergence of DMRG2, DMRG1c, DMRG3s, CBE, AMEn, and DMRG1+GRC in Figure~\ref{fig:lattice_mpi_results}. The per-sweep convergence of DMRG2, DMRG1c, and CBE are nearly indistinguishable from their serial counterparts. For DMRG3s, the distributed version yields a small difference in early sweeps, but closely follows the serial behavior at later sweeps. As for the periodic chain, AMEn is strongly partition-dependent. The DMRG1+GRC method is much smoother than AMEn, but has a late-sweep convergence gap. 

Table~\ref{tab:tri-lattice-relative-cost-scaling} presents a preliminary comparison of sweep times and strong scaling for the distributed methods at a scheduled maximum bond dimension of $\chi_{\max}=5,483$.\footnote{We consider these timings preliminary because the primary focus of this manuscript is algorithmic convergence. Beyond ensuring appropriate contraction ordering, we have not extensively profiled or optimized each distributed implementation. We plan a more detailed performance analysis as part of a GPU extension of this work.} DMRG2, DMRG1c, and DMRG3s exhibit broadly similar scaling from $P=2$ to $P=16$ and have comparable sweep times at $P=16$. AMEn achieves nearly ideal strong scaling over the same range, but its erratic convergence at larger MPI rank counts limits its robustness in the present implementation. CBE likewise achieves nearly ideal strong scaling. Unlike AMEn, CBE also reaches approximately the same energy per site across the partitions considered. DMRG1+GRC exhibits the poorest scaling, consistent with its serial global-correction bottleneck. We also explicitly note that Table~\ref{tab:tri-lattice-relative-cost-scaling} is a sweep-cost comparison, not a comparison to a specific target energy.

\begin{table*}[tb]
\centering
\small
\setlength{\tabcolsep}{4pt}
\caption{Relative sweep timing and strong scaling for the 2D triangular lattice at bond dimension $\chi=5483$. Sweep timings are reported at a common attained maximum MPS bond dimension of $\chi=5{,}483$, the largest bond-dimension threshold reached by every method at every MPI-rank count considered ($P=2,4,8,16$). Times are normalized using the $P=2$ DMRG2 baseline $T_{\mathrm{DMRG2}}(2)=25{,}657.16\,\mathrm{s}$. Here, $S_{P \to 2P } = T_{\mathrm{method}} (P) / T_{\mathrm{method} } (2P)$, and $S_{2\to16} = T_{\mathrm{method}}(2)/T_{\mathrm{method}}(16)$. AMEn$^*$ represents AMEn were the maximum kickrank allowed is 500. Similarly, DMRG1+GRC$^*$ uses a maximum residual rank of $r_z=500$. For both methods, this slows the per-sweep rank growth, but reduces the size of the residual MPS allowing for the method to better fit within the memory of a compute node.}
\label{tab:tri-lattice-relative-cost-scaling}
\begin{tabular}{lcccccccc}
\toprule
& $P=2$ & \multicolumn{2}{c}{$P=4$}
        & \multicolumn{2}{c}{$P=8$}
        & \multicolumn{2}{c}{$P=16$}
        & Overall \\
\cmidrule(lr){3-4}\cmidrule(lr){5-6}\cmidrule(lr){7-8}
Method
& Relative time
& Relative time & $S_{2\to4}$
& Relative time & $S_{4\to8}$
& Relative time & $S_{8\to16}$
& $S_{2\to16}$ \\
\midrule
DMRG2           & 1.000 & 0.512 & 1.95 & 0.333 & 1.54 & 0.181 & 1.84 & 5.52 \\
DMRG1c          & 0.700 & 0.391 & 1.79 & 0.227 & 1.73 & 0.154 & 1.48 & 4.56 \\
AMEn$^{*}$      & 0.529 & 0.275 & 1.93 & 0.138 & 1.99 & 0.066 & 2.10 & 8.02 \\
DMRG3s          & 0.825 & 0.507 & 1.63 & 0.294 & 1.73 & 0.198 & 1.48 & 4.16 \\
CBE             & 1.056 & 0.602 & 1.75 & 0.293 & 2.05 & 0.129 & 2.28 & 8.20 \\
DMRG1+GRC$^{*}$ & 0.713 & 0.504 & 1.41 & 0.344 & 1.46 & 0.204 & 1.69 & 3.50 \\
\bottomrule
\end{tabular}
\end{table*}

Recall that rank growth in DMRG1 with the global Ritz correction is primarily driven by residual-based enrichment. On the triangular cylinder, serial AMEn is competitive but offers no clear per-sweep convergence advantage over the other methods, while distributed AMEn becomes increasingly sensitive to the number of partitions. The global Ritz correction largely suppresses the latter behavior, although DMRG1+GRC still converges more slowly per sweep than DMRG1c at later sweeps in Figure~\ref{fig:lattice_mpi_results}. One possible explanation, consistent with the serial comparison, is that residual-based rank growth is less effective when a limited bond dimension must accommodate many competing correlations across each cut than when it must recover a relatively specific missing correlation, as in the periodic chain. Together with the comparatively poor scaling of the present GRC implementation, these results favor using the correction selectively rather than as the primary mechanism for bond-dimension growth on this benchmark. Similar partition-count sensitivity of distributed AMEn is observed on the nonfrustrated $24\times8$ square-lattice cylinder (see Appendix~\ref{sec:sw_lattice}). Thus, the observed distributed degradation is not unique to the frustrated triangular-lattice Hamiltonian.

\section{Conclusions}
\label{sec:conclusions}

We have developed real-space parallel implementations of several DMRG subspace-enrichment strategies and their hybrid variants, extending the set of enrichment methods available within this parallel framework. We described how the local updates and enrichment steps are incorporated into the distributed sweep, and compared the resulting algorithms with their serial counterparts on three Heisenberg-model benchmarks. We also introduced a global Ritz correction (GRC) as a means of suppressing residual-based enrichment sensitivity to parallel updates. 

The periodic chain illustrates both the promise and the difficulty of distributed enrichment. With the periodic bond represented as a long-range interaction in the open MPS ordering, standard two-site DMRG exhibits prolonged convergence plateaus. Several enrichment methods make more consistent progress in the serial setting, but some develop oscillatory, nonmonotonic energy trajectories as the number of distributed partitions increases. The global Ritz correction substantially suppresses these oscillations and reduces the partition-dependent degradation of residual-based enrichment. This improvement, however, comes with additional computational overhead that limits the achievable speedup. 

The frustrated triangular-lattice cylinder provides a contrasting setting in which distributed two-site DMRG performs particularly well. In the serial calculations, the subspace-enrichment methods, including AMEn, remain competitive but offer no comparably large convergence advantage over DMRG2. In the distributed calculations, DMRG2, DMRG1c, DMRG3s, and CBE largely preserve their serial per-sweep convergence behavior. CBE also exhibits nearly ideal
strong scaling in the sweep-time comparison at a bond-dimension of $\chi=5,483$. AMEn achieves similarly good sweep-time scaling, but its convergence becomes markedly dependent on the number of partitions. The global Ritz correction suppresses much of this instability. Nevertheless, DMRG1+GRC
converges more slowly per sweep than DMRG1c at later sweeps and shows weaker strong scaling in the present implementation. The nonfrustrated $24\times8$ square-lattice cylinder in Appendix~\ref{sec:sw_lattice} likewise exhibits partition-sensitive convergence for distributed AMEn. This sensitivity is therefore not unique to either the frustrated triangular lattice or the periodic chain.

Taken together, these results show that the effectiveness of subspace enrichment in real-space parallel DMRG depends on both how new variational directions are generated and how their cost and convergence change with partition count. Residual-based enrichment is valuable for overcoming the pronounced plateau in the periodic chain, but its favorable serial behavior does not guarantee robust distributed convergence or an advantage on wider cylinders. For the cylinders studied here, DMRG1c and CBE provide competitive routes to bond-dimension growth, while GRC is most promising as a selective correction when partition-dependent convergence becomes problematic. Reducing the cost of that correction and directly comparing the subspaces retained by the different enrichment methods are important next steps.

Future work will extend this code base with accelerator support and parallelism through the performance-portable JACC framework. We plan to evaluate the resulting implementation on GPU-accelerated systems from multiple vendors, including NVIDIA and AMD, and to release the code as open source. Further development will explore tensor sharding and additional symmetry support to increase the accessible system sizes and bond dimensions. These extensions will also provide an opportunity to profile the global Ritz correction and investigate whether applying it selectively can reduce its cost without sacrificing convergence robustness. 

\section*{Acknowledgments}
This work was supported by the U.S. Department of Energy through the Los Alamos National Laboratory. Los Alamos National Laboratory is operated by Triad National Security, LLC, for the National Nuclear Security Administration of U.S. Department of Energy (Contract No. 89233218CNA000001). This manuscript has been authored in part by UT-Battelle LLC under contract DE-AC05-00OR22725 with the US Department of Energy (DOE). The publisher, by accepting the article for publication, acknowledges that the US Government retains a non-exclusive, paid up, irrevocable, world-wide license to publish or reproduce the published form of the manuscript, or allow others to do so, for US Government purposes. The DOE will provide public access to these results per the DOE Public Access Plan (\url{https://www.energy.gov/doe-public-access-plan}). E.P. was supported by the Laboratory Directed Research and Development program of Los Alamos National Laboratory under project number 20240032DR. This research used resources of the National Energy Research Scientific Computing Center (NERSC), a Department of Energy User Facility using NERSC award DDR NESAP - ERCAP 0038459. Awarded under Schrödinger’s \raisebox{-0.2\height}{\includegraphics[height=1.1em]{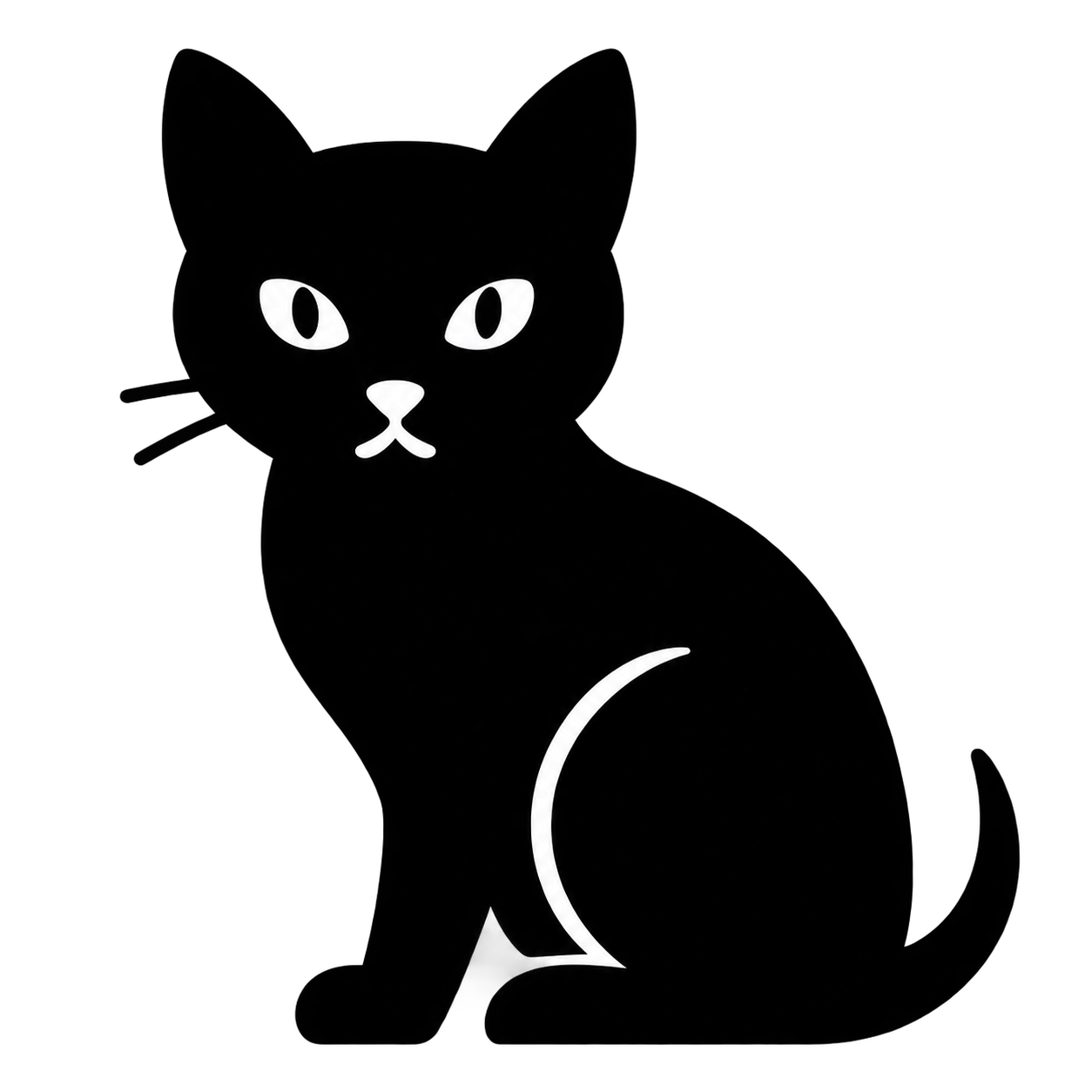}} Devs with PI Patrick Diehl from Los Alamos National Laboratory.
Approved by LANL as LA-UR-26-30075.

\section*{Software and data availability}
The authors plan to release the Julia package as open-source software on GitHub following publication of a second paper describing GPU support. Researchers interested in accessing the code or collaborating are encouraged to contact Matthew Blomquist. The data and scripts used to generate the figures presented in this paper will be available on Zenodo.

\section*{Generative Language Model Usage Disclaimer}
ChatGPT 5.6 Terra (High) was used solely to assist with identifying additional literature for the survey. The authors independently reviewed and verified all cited references. Google Gemini 4 Argon was used to create automated plotting scripts for the figures herein based on author provided examples and to organize data for preparation for Zenodo. Claude Opus 4.5 was used with Claude Code CLI for general debugging (\textit{e.g.}, reconciling \textit{ITensors.jl} and \textit{ITensorsMPS.jl} tagging and checking for compute/memory efficient contraction ordering of tensors). 

\printcredits

\appendix

\section{Cylindrical Heisenberg Model}   
\label{sec:sw_lattice}

\begin{figure*}[pos=tbp]
    \centering
    \includegraphics[width=0.8\linewidth]{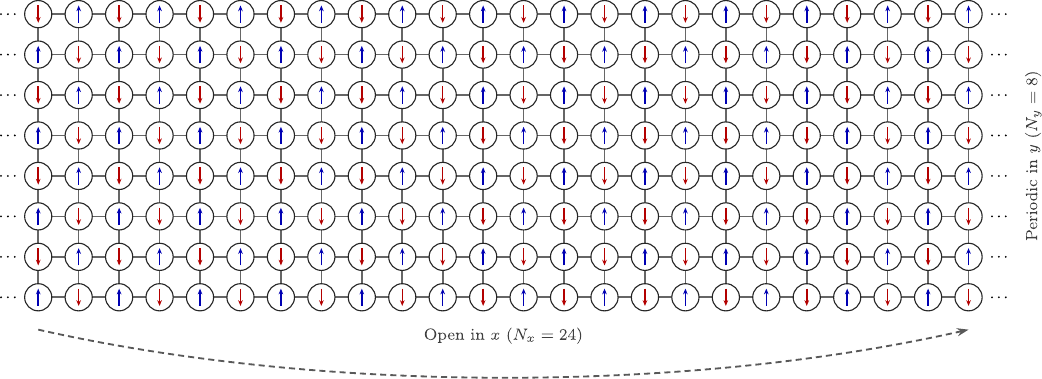}
    \caption{Schematic of the 2D Heisenberg quantum Hamiltonian which we also run the distributed DMRG calculations on. This is specifically a 2D grid antiferromagnetic $24 \times 8$ Heisenberg model with periodic boundaries along the 8-site y axis. 
    The nodes represent a single spin $\mathbf{S}_i = (S_i^x,S_i^y,S_i^z)$. The staggered spins represent the expected typical ordering due to the isotropic antiferromagnetic coupling interactions between neighboring spins. }
    \label{fig:model_diagram_2D_Heisenberg}
\end{figure*}

We consider the $S=1/2$ Heisenberg model on a $N_x \times N_y = 24 \times 8$ ($N=192$) cylinder, rendered in Fig.~\ref{fig:model_diagram_2D_Heisenberg}, which was originally used by Stoudenmire and White \cite{stoudenmire2013pdmrg} to benchmark the parallel scaling of real-space parallel DMRG. Using the Hamiltonian
\begin{align}
    H = \sum_{\langle i, j \rangle} \mathbf{S}_i \cdot \mathbf{S}_j = \qquad \qquad \nonumber \\ 
    \sum_{\langle i, j \rangle} \left ( S_i^z S_j^z + \frac{1}{2} \left ( S_i^+ S_j^- + S_i^- S_j^+ \right ) \right ),
    \label{eq:square_heisenberg}
\end{align}
we impose periodic boundary conditions along the shorter $y$ direction ($N_y = 8$) and open boundary conditions along the $x$ direction ($N_x = 24$). Because the cylindrical wrap introduces longer-range 1D couplings across each $8$-site column while maintaining reflection symmetry along the length of the cylinder, this problem is particularly useful for directly comparing our parallel scaling, load-balancing, and communication protocols against the reference real-space parallel DMRG.

Following Stoudenmire and White \cite{stoudenmire2013pdmrg}, we run the algorithms for $10$ sweeps using the rank schedule $\chi \in {100, 200, 400, 600, 800, 1000, 1200, 1600, 2000, 2000}$. In addition to the max bond dimension truncation, we also set a truncation cutoff $\epsilon = 10^{-12}$. We continue to set the maximum residual bond dimension to $r_z = 25$ for DMRG2+AMEn and CBE+AMEn. For the AMEn algorithm, however, the residual MPS is the primary mode for rank growth and we use the kickrank schedule $r_z \in {100, 200, 200, 200, 200, 200, 200, 400, 400, 100}$ in order to reach the specified maximum bond dimension at each sweep. For the distributed implementations, we use $5$ warm up sweeps at MPS bond dimension $\chi=10$ with the serial DMRG2 algorithm or use AMEn for the distributed AMEn implementation. Similar to the previous example, we set the pseudo-inverse cutoff to $\nu=10^{-12}$ and use $64$ BLAS threads per node.

\begin{figure*}[pos=tbp]
    \centering
    \includegraphics[width=0.95\linewidth]{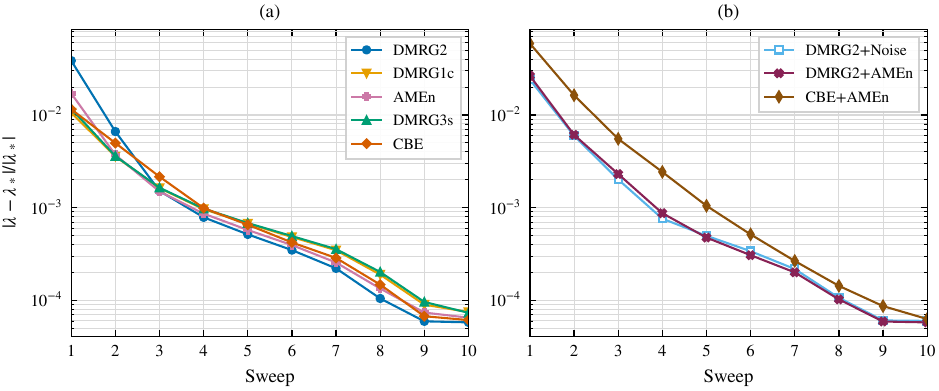}
    \caption{Per-sweep convergence comparison of the standard serial methods (DMRG2, DMRG1c, AMEn, DMRG3s, and CBE) and the hybrid serial methods (DMRG2+Noise, DMRG2+AMEn, and CBE+AMEn) for the $24 \times 8$ square-cylindrical lattice. Here, $\lambda_*=-127.194\,836\,338$ is a numerical reference obtained from a DMRG2 calculation with maximum bond dimension $\chi=4000$.}
    \label{fig:sw-lattice-serial}
\end{figure*}

\begin{figure*}[pos=tbp]
    \centering
    \includegraphics[width=0.95\linewidth]{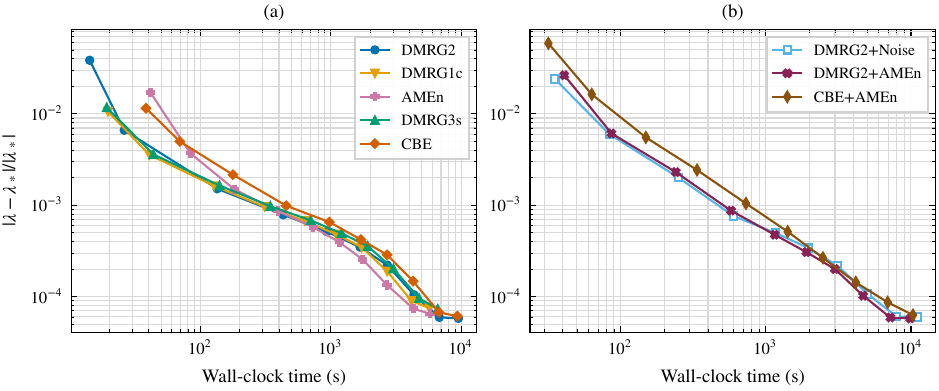}
    \caption{Timing comparison of the standard serial methods (DMRG2, DMRG1c, AMEn, DMRG3s, and CBE) and the hybrid serial methods (DMRG2+Noise, DMRG2+AMEn, and CBE+AMEn) for the $24 \times 8$ square-cylindrical lattice. Here, $\lambda_*=-127.194\,836\,338$ is a numerical reference obtained from a DMRG2 calculation with maximum bond dimension $\chi=4000$.}
    \label{fig:sw-lattice-serial-timing}
\end{figure*}

In Figure~\ref{fig:sw-lattice-serial}, we show the per-sweep convergence for this example using the standard methods (DMRG2, DMRG1c, AMEn, DMRG3s, and CBE) and also the hybrid variations of these algorithms (DMRG2+Noise, DMRG2+AMEn, and CBE+AMEn). In Figure~\ref{fig:sw-lattice-serial-timing} we report the corresponding wall-clock for each of the serial algorithms. Here we can clearly see that the standard DMRG2 is an exceptionally strong method as it converges the best per-sweep while remaining quite competitive with the one-site variations. Furthermore, the hybrid algorithms, for this example, do not improve the rate of convergence in any appreciable way. That being said, there is a slight improvement using the wall-clock time using the AMEn method. However, the advantages shown here are much more modest than for the periodic chain example. Nevertheless, this example demonstrates strong performance using the serial DMRG2 method.  

\begin{figure*}[pos=tb]
    \centering
    \includegraphics[width=0.32\linewidth]{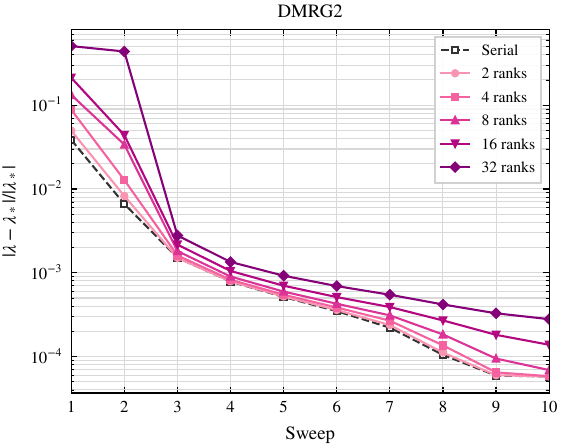}
    \hfill
    \includegraphics[width=0.32\linewidth]{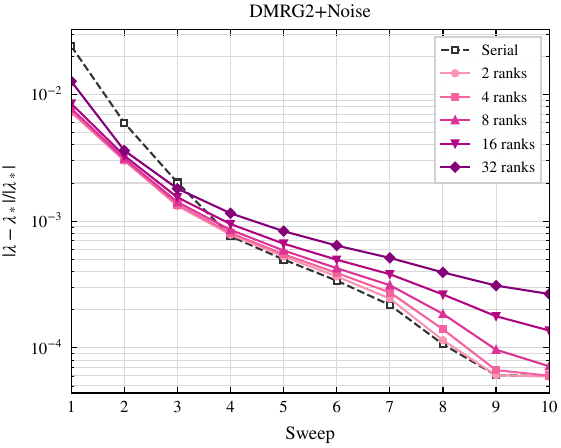}
    \hfill
    \includegraphics[width=0.32\linewidth]{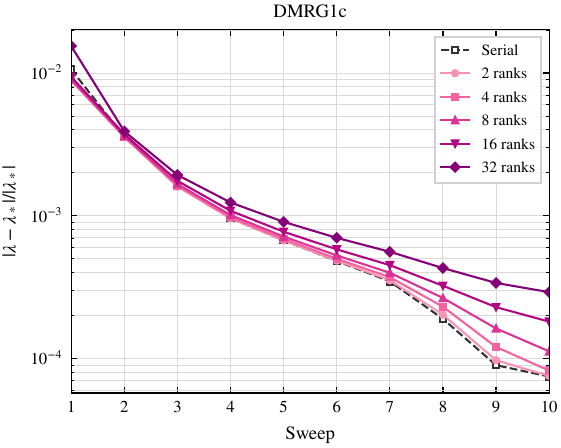}

    \includegraphics[width=0.32\linewidth]{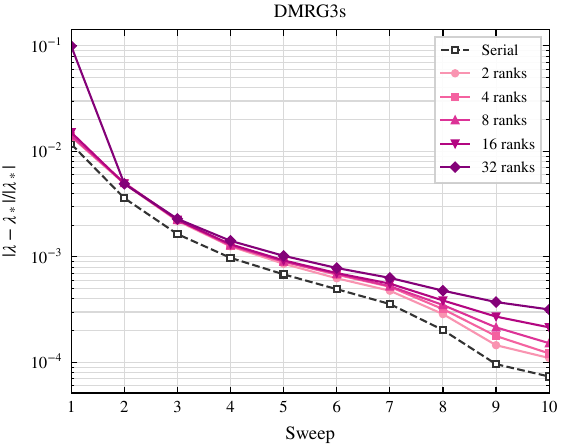}
    \hfill
    \includegraphics[width=0.32\linewidth]{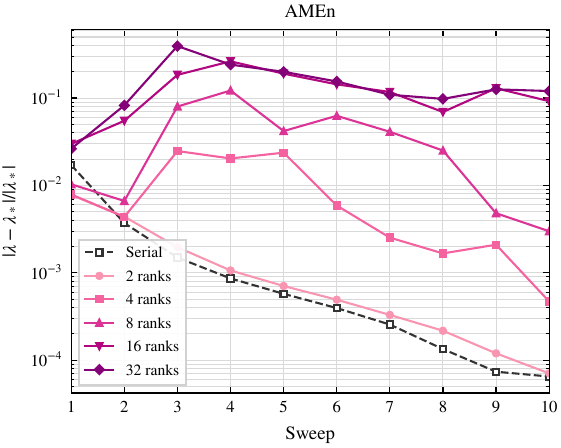}
    \hfill
    \includegraphics[width=0.32\linewidth]{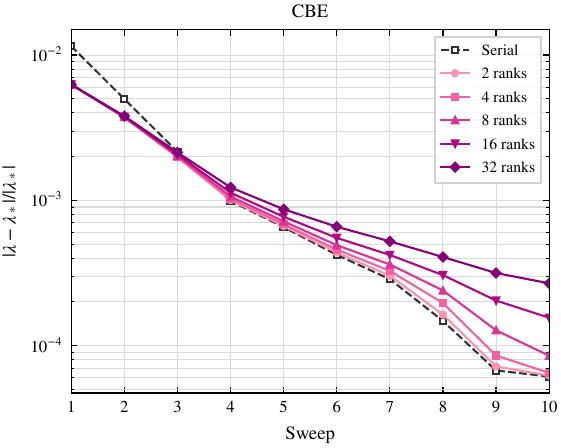}

    \caption{Convergence per sweep of the ground-state energy for the cylindrical Heisenberg model on a $24 \times 8$ lattice across the serial baseline and distributed runs with $P \in \{2, 4, 8, 16, 32\}$ MPI ranks. Panels show, from left to right and top to bottom: DMRG2, DMRG2+Noise, DMRG1c \cite{white2005dmrg1c}, DMRG3s \cite{hubig2015dmrg3s}, AMEn \cite{dolgov2014dmrg_amen}, and CBE \cite{gleis2023dmrgcbe}. Here, $\lambda_*=-127.194\,836\,338$ is a numerical reference obtained from a DMRG2 calculation with maximum bond dimension $\chi=4000$.}
    \label{fig:sw_lattice_mpi_results}
\end{figure*}

Moving to the distributed implementations, we focus our attention on a subset of the algorithms. We specifically compare the DMRG2, DMRG2+noise, DMRG1c, DMRG3s, AMEn, and CBE. In Figure~\ref{fig:sw_lattice_mpi_results}, we show the per-sweep convergence of the distributed methods for $P \in \{2, 4, 8, 16, 32\}$ MPI ranks. Here, we see some initial discrepancies from a deliberately low-rank warmup. Initial differences associated with the low-rank warmup diminish after the first few sweeps for most methods. Nevertheless, several non-AMEn methods show a modest increase in the final energy difference as $P$ increases. AMEn displays a much stronger partition-count dependence, including poor late-sweep convergence at the largest $P$. Since this square-lattice model has no $J_2$ frustration, the analogous behavior on the triangular cylinder is not specific to that interaction.

\begin{figure*}
    \centering
    \includegraphics[width=0.95\linewidth]{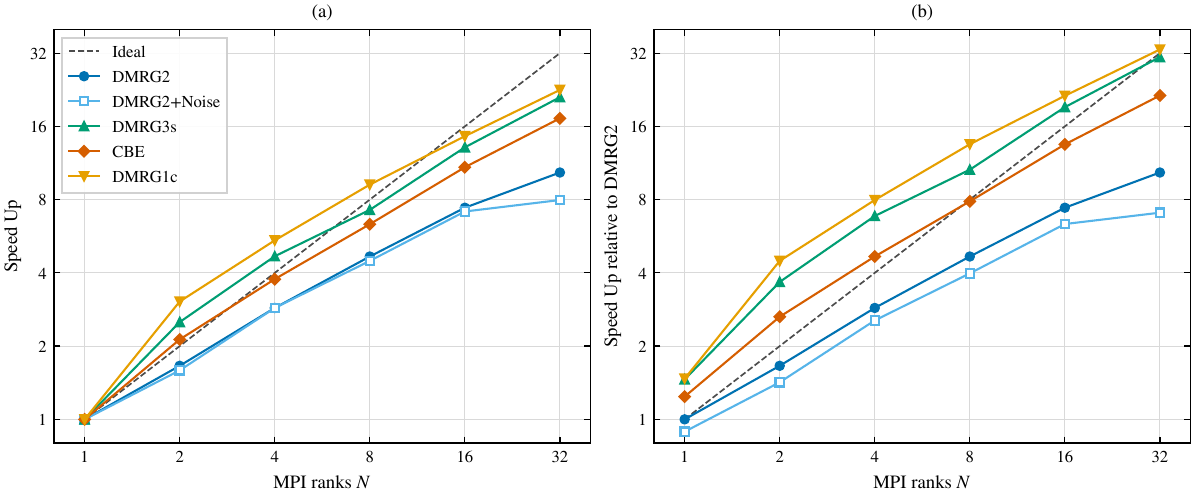}
    \caption{Strong scaling of DMRG2, DMRG2+Noise, DMRG1c~\cite{white2005dmrg1c}, DMRG3s~\cite{hubig2015dmrg3s}, and CBE~\cite{gleis2023dmrgcbe} for the Heisenberg model on a $24 \times 8$ cylinder. All methods use the same maximum bond dimension $\chi_{\max} = 2,000$, and, following Stoudenmire and White~\cite{stoudenmire2013pdmrg}, timings are the wall-clock time of the final sweep. (a)~Speed up of each method relative to its own single-rank run. (b)~Speed up relative to single-rank DMRG2, which combines per-sweep method cost and parallel scaling. The dashed line indicates ideal linear scaling, which in panel~(b) applies to DMRG2.}
    \label{fig:sw_lattice_strong_scale}
\end{figure*}

To give a general sense of the relative run times of the distributed methods and their serial counterparts, Figure~\ref{fig:sw_lattice_strong_scale} $(a)$ reports the strong scaling of each method. Following~\cite{stoudenmire2013pdmrg}, we measure the wall-clock time of the final sweep and normalize it by the corresponding serial run. These results should be regarded as preliminary. Our implementations have not yet undergone detailed performance analysis or optimization, and we defer this to the GPU extension of this work. Furthermore, as seen in Figure~\ref{fig:sw_lattice_mpi_results}, the methods themselves are not converging at the same final energy. With these limitations in mind, DMRG1c and DMRG3s scale best, exceeding the ideal speedup at small rank counts and remaining close to it at larger rank counts. This superlinear behavior should be interpreted with care. Although the serial and distributed runs share the same maximum bond dimension, the bond dimensions across the chain in the final sweep are not identical, so the final-sweep timings do not correspond to exactly equal amounts of work or for each algorithm to achieve a given accuracy. DMRG2 and DMRG2+Noise scale similarly to each other but well below ideal, with DMRG2+Noise leveling off at the largest rank count. In $(b)$ of Figure~\ref{fig:sw_lattice_strong_scale}, we show the speedup for each method with the standard DMRG2 set as the baseline method. This allows us to quickly see the potential speedup for the subspace enrichment methods and, in particular, the potential benefits of one-site methods. 

\begin{figure*}[pos=tbp]
    \centering
    \includegraphics[width=0.47\linewidth]{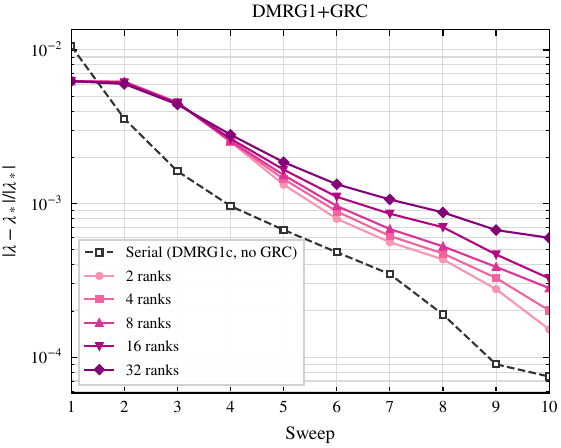}
    \hfill
    \includegraphics[width=0.47\linewidth]{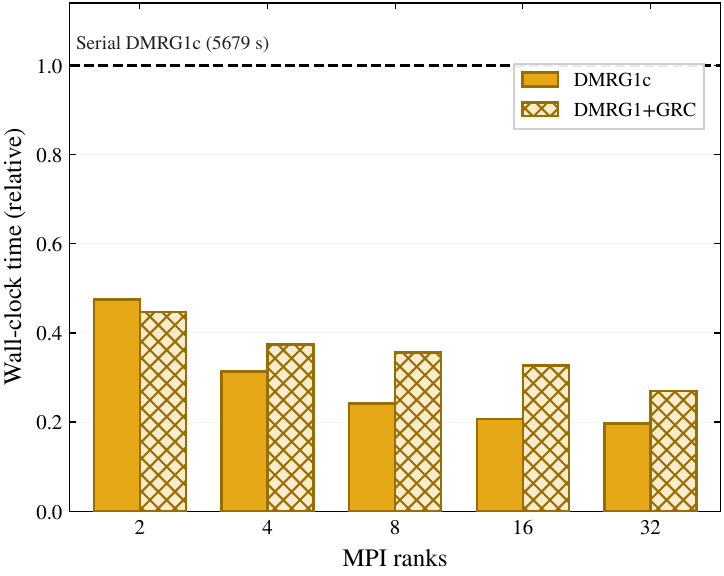}
    \caption{Per-sweep convergence (left) and scaling comparison (right) of the DMRG1+GRC method for the cylindrical Heisenberg model on a $24 \times 8$ lattice across $P \in \{1, 2, 4, 8, 16, 32\}$ MPI ranks. Serial baseline for the wall-clock timing is taken from DRMG1c. Here, the reference $\lambda_*=-127.194 \ 836 \ 338$ is the ground state energy computed using DMRG2 with bond dimension $\chi = 4000$.}
    \label{fig:sw-lattice-grc}
\end{figure*}

We conclude by showing the performance of the one-site DMRG method using the global Ritz correction in Figure~\ref{fig:sw-lattice-grc}. For this implementation, we use a maximum Ritz rank of $r_z=50$ at each sweep and compare the performance of this method with DMRG1c. On the left of Figure~\ref{fig:sw-lattice-grc} we see the per-sweep convergence behavior and on the right, we see the wall-clock solution time of the method compared with DMRG1c. Here, we see a late-sweep convergence gap as the number of ranks increases similar to the triangular lattice example. 

\section{Related work}
\label{app:related_work}
The related-work discussion considers two complementary aspects. Table~\ref{tab:parallel-dmrg} focuses on applications, reporting the largest model size and bond dimension simulated, together with details about computational scale and parallelism. These values reflect the reported simulations and do not necessarily represent the maximum model size or bond dimension supported by each tool. Table~\ref{tab:dmrg:software} surveys available open-source software and compares the features provided by each package.

\subsection{Applications}

\begin{table*}[pos=tbp]
    \centering
    \caption{Comparison of distributed and parallel DMRG implementations.
    Largest model and maximum bond dimension may correspond to different
    calculations within each work. For the chemistry models, each site corresponds to a $4$ dimensional Hilbert space.}
    \label{tab:parallel-dmrg}
    \small
    \setlength{\tabcolsep}{3.5pt}
    \resizebox{0.98\linewidth}{!}{%
    \begin{tabular}{
        c|c c c c c c c c}
        Ref &
        Arch. &
        Scale &
        Mem &
        Parallelism &
        Sym. &
        Largest model &
        Max. $D/M$ &
        Geometry and model \\
        \hline

        \cite{stoudenmire2013pdmrg}
        & CPU
        & 10 nodes
        & NR
        & Real-space
        & U(1)
        & $20\times10$ (200 sites)
        & 5,000
        & 2D, Spin \\

        \cite{Kantian2019MassivelyParallelDMRG}
        & CPU
        & O(100) nodes
        & NR
        & MPO/block
        & U(1)
        & $40\times8$ (320 sites)
        & 18,000
        & 2D, $U$-$V$ Hubbard \\

        \cite{Brabec2021MassivelyParallel}
        & CPU
        & $\sim$2k cores
        & 128 GB/node
        & Operator + symmetry
        & QC
        & CAS(113e,76o) (76 sites)
        & 6,000
        & Dense, QC \\

        \cite{Levy2020DistributedDMRG}
        & CPU
        & 256 nodes
        & 128 GB/node
        & Tensor distrib.
        & U(1)
        & $20\times10$ (200 sites)
        & 32,768
        & 2D, $J_1$-$J_2$ \\

        \cite{Ganahl2023TPUDMRG}
        & TPU
        & 1,024 cores
        & 16 GB/core
        & Tensor sharding
        & None
        & $20\times20$ (400 sites)
        & 65,536
        & 2D, Ising \\

        \cite{xiang2024distributed}
        & GPU
        & 48 A100
        & 80 GB/GPU
        & Operator + batch
        & Abelian
        & CAS(114e,73o) (73 sites)
        & 14,000
        &dense, QC \\

        \cite{zhai2021pdmrg}
        & CPU
        & 2,800 cores
        & 384 GB/node
        & Multi-level
        & U(1)/ SU(2)
        & CAS(30e,108o) (108 sites)
        & $\sim$6,200
        & dense, QC \\\hline
    \end{tabular}
}
\end{table*}

\begin{table*}[pos=tbp]
    \centering
    \small
    \setlength{\tabcolsep}{3pt}
    \caption{Open-source software packages supporting DMRG.}
    \label{tab:dmrg:software}
    \begin{tabularx}{\linewidth}{
        l
        >{\centering\arraybackslash}X
        >{\centering\arraybackslash}X
        >{\centering\arraybackslash}X
        >{\centering\arraybackslash}X
        >{\centering\arraybackslash}X}
        \hline
        Package &
        Shared memory &
        Distributed memory &
        GPU &
        Language &
        Reference \\
        \hline

        block2\footnotemark &
        OpenMP/BLAS &
        \cmark &
        \xmark &
        \texttt{C++}/Python &
        \cite{zhai2023block2} \\

        CheMPS2\footnotemark &
        OpenMP &
        \cmark &
        \xmark &
        \texttt{C++}/Python &
        \cite{CheMPS2cite1} \\

        ITensorMPS.jl\footnotemark &
        CPU threads &
        \xmark &
        NVIDIA, AMD, Apple &
        Julia &
        \cite{SciPostPhysCodeb.4} \\

        SUNDMRG.jl\footnotemark &
        CPU threads &
        CUDA-aware MPI &
        NVIDIA &
        Julia &
        \cite{yamada2026gappedtopologicalspinorbitalliquid} \\

        UltraDMRG\footnotemark &
        CPU threads &
        \cmark &
        NVIDIA &
        \texttt{C++} &
        --- \\

        DMRG++\footnotemark &
        OpenMP &
        \cmark &
        NVIDIA, AMD, Intel &
        \texttt{C++} &
        \cite{Alvarez_The_density_matrix_2009} \\

        TeNPy\footnotemark &
        BLAS &
        \xmark &
        \xmark &
        Python &
        \cite{tenpy2024} \\

        QCMaquis\footnotemark &
        BLAS &
        \cmark &
        \xmark &
        \texttt{C++} &
        \cite{szenes2025qcmaquis} \\
        \hline
    \end{tabularx}
\end{table*}

\addtocounter{footnote}{-7}
\footnotetext{\url{https://block2.readthedocs.io/en/stable/}}
\stepcounter{footnote}
\footnotetext{\url{https://github.com/SebWouters/CheMPS2}}
\stepcounter{footnote}
\footnotetext{\url{https://github.com/ITensor/ITensorMPS.jl}}
\stepcounter{footnote}
\footnotetext{\url{https://github.com/MGYamada/SUNDMRG.jl}}
\stepcounter{footnote}
\footnotetext{\url{https://github.com/Phy-Ren/UltraDMRG/}}
\stepcounter{footnote}
\footnotetext{\url{https://github.com/dmrgpp-project/dmrgpp}}
\stepcounter{footnote}
\footnotetext{\url{https://github.com/tenpy/tenpy}}
\stepcounter{footnote}
\footnotetext{\url{https://github.com/qcscine/qcmaquis}}


Stoudenmire \textit{et al.}~\cite{stoudenmire2013pdmrg} simulated 2D spin systems with 200 sites on up to 10 nodes using real-space parallelism. Details about hardware was not reported. Kantian \textit{et al.}~\cite{Kantian2019MassivelyParallelDMRG} simulated U-V Hubbard model with 512 sites on up to several hundreds nodes using MPO/block parallelism. Simulations were ran on CSCC's Piz Daint with two Intel\textsuperscript{\textregistered} Xeon\textsuperscript{\textregistered} E5-2695 v4 @ 2.10GHz and 128 GB memory per node\footnote{\url{https://www.cscs.ch/computers/piz-daint}}. Brabec \textit{et al.}~\cite{Brabec2021MassivelyParallel} simulated dense QC models with maximal 76 sites on up to 2000 cores using operator and symmetry parallelism. The calculations were executed on the Salomon supercomputer\footnote{\url{https://www.it4i.cz/en/infrastructure/salomon}} at the Czech National Supercomputing center with two Intel Xeon E5-2680v3 @ 2.5 GHz with 24 cores each and 128 GB memory per node. Levy \textit{et al.}~\cite{Levy2020DistributedDMRG} simulated 2D $J_1$-$J_2$ up to 200 sites up to 256 nodes using tensor distribution as parallelism. Some simulations were executed on NCSA's Blue Waters\footnote{\url{https://www.ncsa.illinois.edu/research/project-highlights/blue-waters/}} with two AMD Opteron 6276 processors @ 2.3 GHz, with 16 cores each (32 cores per node), and 64 GB of memory per node. others were executed on TACC's Stampede2 with one Intel Xeon Phi 7250 “Knights Landing” processor at 1.4~GHz, with 68 cores and 96~GB of DDR4 memory per node. Ganahl \textit{et al.}~\cite{Ganahl2023TPUDMRG} simulated 2D ising models with 400 sites up to 1,024 Tensor Processing Units (TPU) cores using tensor sharding. In this work, we focus on Google’s third-generation Tensor Processing Units (TPU v3). Each TPU v3 board comprises eight TPU cores, and up to 256 boards can be interconnected to form a TPU v3 pod with 2,048 cores. Xiang \textit{et al.}~\cite{xiang2024distributed} simulated dense QC with 73 sites on up to 40 NVIDIA A100 GPUS using operator and batch parallelism. They used two different systems: \textit{1)} 2 ARM Huawei Kunpeng 920 CPUs @ 3 Ghz with 64 cores each, 250 GB memory, and one NVIDIA A100 with 40 GB memory and \textit{2)} Intel Xeon Gold 8358 @ 2.6 GHz with 32 cores each, 1.5 TB memory, and one NVIDIA A100 with 80 GB memory. All details are summarized in Table~\ref{tab:parallel-dmrg}.

\subsection{Available software packages}

A detailed survey, including 37 DMRG software packages, was conducted in~\cite{SEHLSTEDT2026110136}. We will refer the interested reader to that survey for a full overview. Since this paper focuses on distributed memory DMRG, we restrict ourselves to software packages with either distributed memory capabilities or GPU acceleration. Table~\ref{tab:dmrg:software} lists these packages. \textit{block2}~\cite{zhai2023block2} uses OpenMP/BLAS for node parallelism and the Message Passing Interface (MPI) for distributed computations and is written in C\texttt{++}/Python. Its main application is quantum chemistry.\textit{CheMPS2}~\cite{CheMPS2cite1} uses OpenMP for parallelism and MPI for distributed memory and is written in C\texttt{++}/Python. The main application is spin-adapted chemistry. \textit{ITensorMPS.jl}~\cite{SciPostPhysCodeb.4} uses CPU threads for parallelism, has no distributed capabilities, and provides support for NVIDIA, AMD, and Apple Silicon acceleration cards. It is written in Julia and provides flexible DMRG and TDVP applications. \textit{SUNDMRG.jl} uses CPU threads and CUDA-aware MPI and is written in Julia and simulates SU(N) models. \textit{UltraDMRG} uses CPU threads and supports NVIDIA GPUs for large lattice calculations. \textit{DMRG}\texttt{++} used Kokkos to support OpenMP and NVIDIA, AMD, and Intel GPUs. \textit{QCMaquis} is written in C\texttt{++} and provides a DMRG algorithm for quantum chemical Hamiltonians in its matrix product state-matrix product operator (MPS-MPO) formulation.


\bibliographystyle{elsarticle-num}

\bibliography{references}

@article{White:1992,
  title = {Density matrix formulation for quantum renormalization groups},
  author = {White, Steven R.},
  journal = {Phys. Rev. Lett.},
  volume = {69},
  issue = {19},
  pages = {2863--2866},
  numpages = {0},
  year = {1992},
  month = {Nov},
  publisher = {American Physical Society},
  doi = {10.1103/PhysRevLett.69.2863},
  url = {https://link.aps.org/doi/10.1103/PhysRevLett.69.2863}
}

@article{White:1993,
  title = {Density-matrix algorithms for quantum renormalization groups},
  author = {White, Steven R.},
  journal = {Phys. Rev. B},
  volume = {48},
  issue = {14},
  pages = {10345--10356},
  numpages = {0},
  year = {1993},
  month = {Oct},
  publisher = {American Physical Society},
  doi = {10.1103/PhysRevB.48.10345},
  url = {https://link.aps.org/doi/10.1103/PhysRevB.48.10345}
}

@article{Schollock:2005,
  title = {The density-matrix renormalization group},
  author = {Schollw\"ock, U.},
  journal = {Rev. Mod. Phys.},
  volume = {77},
  issue = {1},
  pages = {259--315},
  numpages = {0},
  year = {2005},
  month = {Apr},
  publisher = {American Physical Society},
  doi = {10.1103/RevModPhys.77.259},
  url = {https://link.aps.org/doi/10.1103/RevModPhys.77.259}
}

@article{Hallberg:2006,
author = {Karen A. Hallberg},
title = {New trends in density matrix renormalization},
journal = {Advances in Physics},
volume = {55},
number = {5-6},
pages = {477--526},
year = {2006},
publisher = {Taylor \& Francis},
doi = {10.1080/00018730600766432},
URL = { https://doi.org/10.1080/00018730600766432
},
eprint = { https://doi.org/10.1080/00018730600766432
}
}

@Article{Verstraete:2023,
author={Verstraete, Frank
and Nishino, Tomotoshi
and Schollw{\"o}ck, Ulrich
and Ba{\~{n}}uls, Mari Carmen
and Chan, Garnet K.
and Stoudenmire, Miles E.},
title={Density matrix renormalization group, 30 years on},
journal={Nature Reviews Physics},
year={2023},
month={May},
day={01},
volume={5},
number={5},
pages={273-276},
issn={2522-5820},
doi={10.1038/s42254-023-00572-5},
url={https://doi.org/10.1038/s42254-023-00572-5}
}

@Article{Fannes:1992,
author={Fannes, M.
and Nachtergaele, B.
and Werner, R. F.},
title={Finitely correlated states on quantum spin chains},
journal={Communications in Mathematical Physics},
year={1992},
month={Mar},
day={01},
volume={144},
number={3},
pages={443-490},
issn={1432-0916},
doi={10.1007/BF02099178},
url={https://doi.org/10.1007/BF02099178}
}

@article{Vidal:2004,
  title = {{Efficient Simulation of One-Dimensional Quantum Many-Body Systems}},
  author = {Vidal, Guifr\'e},
  journal = {Phys. Rev. Lett.},
  volume = {93},
  issue = {4},
  pages = {040502},
  numpages = {4},
  year = {2004},
  month = {Jul},
  publisher = {American Physical Society},
  doi = {10.1103/PhysRevLett.93.040502},
  url = {https://link.aps.org/doi/10.1103/PhysRevLett.93.040502}
}

@article{White-Feiguin:2004,
  title = {{Real-Time Evolution Using the Density Matrix Renormalization Group}},
  author = {White, Steven R. and Feiguin, Adrian E.},
  journal = {Phys. Rev. Lett.},
  volume = {93},
  issue = {7},
  pages = {076401},
  numpages = {4},
  year = {2004},
  month = {Aug},
  publisher = {American Physical Society},
  doi = {10.1103/PhysRevLett.93.076401},
  url = {https://link.aps.org/doi/10.1103/PhysRevLett.93.076401}
}

@article{Feiguin:2005,
  title = {{Finite-temperature density matrix renormalization using an enlarged Hilbert space}},
  author = {Feiguin, Adrian E. and White, Steven R.},
  journal = {Phys. Rev. B},
  volume = {72},
  issue = {22},
  pages = {220401(R)},
  numpages = {4},
  year = {2005},
  month = {Dec},
  publisher = {American Physical Society},
  doi = {10.1103/PhysRevB.72.220401},
  url = {https://link.aps.org/doi/10.1103/PhysRevB.72.220401}
}

@article{Dukelsky:2001,
  title = {New approach to large-scale nuclear structure calculations},
  author = {Dukelsky, J. and Pittel, S.},
  journal = {Phys. Rev. C},
  volume = {63},
  issue = {6},
  pages = {061303(R)},
  numpages = {4},
  year = {2001},
  month = {May},
  publisher = {American Physical Society},
  doi = {10.1103/PhysRevC.63.061303},
  url = {https://link.aps.org/doi/10.1103/PhysRevC.63.061303}
}

@article{Thakur:2008,
  title = {Density matrix renormalization group study of $^{48}\mathrm{Cr}$ and $^{56}\mathrm{Ni}$},
  author = {Thakur, B. and Pittel, S. and Sandulescu, N.},
  journal = {Phys. Rev. C},
  volume = {78},
  issue = {4},
  pages = {041303(R)},
  numpages = {4},
  year = {2008},
  month = {Oct},
  publisher = {American Physical Society},
  doi = {10.1103/PhysRevC.78.041303},
  url = {https://link.aps.org/doi/10.1103/PhysRevC.78.041303}
}

@misc{Gibbs:2026,
      title={Low $T$-count preparation of nuclear eigenstates with tensor networks}, 
      author={Joe Gibbs and Lukasz Cincio and Chandan Sarma and Zoë Holmes and Paul Stevenson},
      year={2026},
      eprint={2603.11156},
      archivePrefix={arXiv},
      primaryClass={quant-ph},
      url={https://arxiv.org/abs/2603.11156}, 
}

@article{Eisert:2010,
  title = {{Colloquium: Area laws for the entanglement entropy}},
  author = {Eisert, J. and Cramer, M. and Plenio, M. B.},
  journal = {Rev. Mod. Phys.},
  volume = {82},
  issue = {1},
  pages = {277--306},
  numpages = {0},
  year = {2010},
  month = {Feb},
  publisher = {American Physical Society},
  doi = {10.1103/RevModPhys.82.277},
  url = {https://link.aps.org/doi/10.1103/RevModPhys.82.277}
}

@article{Papadimitriou:2013,
  title = {Ab initio no-core Gamow shell model calculations with realistic interactions},
  author = {Papadimitriou, G. and Rotureau, J. and Michel, N. and P\l{}oszajczak, M. and Barrett, B. R.},
  journal = {Phys. Rev. C},
  volume = {88},
  issue = {4},
  pages = {044318},
  numpages = {15},
  year = {2013},
  month = {Oct},
  publisher = {American Physical Society},
  doi = {10.1103/PhysRevC.88.044318},
  url = {https://link.aps.org/doi/10.1103/PhysRevC.88.044318}
}

@article{Verstraete:2004,
  title = {{Matrix Product Density Operators: Simulation of Finite-Temperature and Dissipative Systems}},
  author = {Verstraete, F. and Garc\'{\i}a-Ripoll, J. J. and Cirac, J. I.},
  journal = {Phys. Rev. Lett.},
  volume = {93},
  issue = {20},
  pages = {207204},
  numpages = {4},
  year = {2004},
  month = {Nov},
  publisher = {American Physical Society},
  doi = {10.1103/PhysRevLett.93.207204},
  url = {https://link.aps.org/doi/10.1103/PhysRevLett.93.207204}
}

@article{Baiardi:2020,
    author = {Baiardi, Alberto and Reiher, Markus},
    title = {{The density matrix renormalization group in chemistry and molecular physics: Recent developments and new challenges}},
    journal = {The Journal of Chemical Physics},
    volume = {152},
    number = {4},
    pages = {040903},
    year = {2020},
    month = {01},
    issn = {0021-9606},
    doi = {10.1063/1.5129672},
    url = {https://doi.org/10.1063/1.5129672},
}

@article{ma2026investigation,
  title={Investigation of the J 1-J 2 Heisenberg model on the triangular lattice: A study with projected entangled-pair states},
  author={Ma, Litao and Tu, Wei-Lin and Poilblanc, Didier and Chen, Ji-Yao},
  journal={Physical Review B},
  volume={114},
  number={36},
  pages={365115},
  year={2026},
  publisher={APS}
}

@article{white2005dmrg1c,
  title={Density matrix renormalization group algorithms with a single center site},
  author={White, Steven R},
  journal={Physical Review B—Condensed Matter and Materials Physics},
  volume={72},
  number={18},
  pages={180403},
  year={2005},
  publisher={APS}
}

@article{hubig2015dmrg3s,
  title={{Strictly single-site DMRG algorithm with subspace expansion}},
  author={Hubig, Claudius and McCulloch, Ian P and Schollw{\"o}ck, Ulrich and Wolf, F Alexander},
  journal={Physical Review B},
  volume={91},
  number={15},
  pages={155115},
  year={2015},
  publisher={APS}
}

@article{Kantian2019MassivelyParallelDMRG,
  author  = {Kantian, Adrian and Dolfi, Michele and Troyer, Matthias and Giamarchi, Thierry},
  title   = {{Understanding Repulsively Mediated Superconductivity of Correlated Electrons via Massively Parallel {DMRG}}},
  journal = {Physical Review B},
  volume  = {100},
  number  = {7},
  pages   = {075138},
  year    = {2019},
  doi     = {10.1103/PhysRevB.100.075138},
  eprint  = {1903.12184},
  archivePrefix = {arXiv},
  primaryClass  = {cond-mat.str-el}
}

@article{gleis2023dmrgcbe,
  title = {{Controlled Bond Expansion for Density Matrix Renormalization Group Ground State Search at Single-Site Costs}},
  author = {Gleis, Andreas and Li, Jheng-Wei and von Delft, Jan},
  journal = {Phys. Rev. Lett.},
  volume = {130},
  issue = {24},
  pages = {246402},
  numpages = {8},
  year = {2023},
  month = {Jun},
  publisher = {American Physical Society},
  doi = {10.1103/PhysRevLett.130.246402},
  url = {https://link.aps.org/doi/10.1103/PhysRevLett.130.246402}
}

@inproceedings{dolgov2014dmrg_amen,
  title={Corrected one-site density matrix renormalization group and alternating minimal energy algorithm},
  author={Dolgov, Sergey V and Savostyanov, Dmitry V},
  booktitle={Numerical Mathematics and Advanced Applications-ENUMATH 2013: Proceedings of ENUMATH 2013, the 10th European Conference on Numerical Mathematics and Advanced Applications, Lausanne, August 2013},
  pages={335--343},
  year={2014},
  organization={Springer}
}

@article{dolgov2014amen,
author = {Dolgov, Sergey V. and Savostyanov, Dmitry V.},
title = {{Alternating Minimal Energy Methods for Linear Systems in Higher Dimensions}},
journal = {SIAM Journal on Scientific Computing},
volume = {36},
number = {5},
pages = {A2248-A2271},
year = {2014},
doi = {10.1137/140953289},
URL = { 
        https://doi.org/10.1137/140953289
},
eprint = { 
        https://doi.org/10.1137/140953289
}
}

@article{stoudenmire2013pdmrg,
  author  = {Stoudenmire, E. M. and White, Steven R.},
  title   = {{Real-Space Parallel Density Matrix Renormalization Group}},
  journal = {Physical Review B},
  volume  = {87},
  number  = {15},
  pages   = {155137},
  year    = {2013},
  doi     = {10.1103/PhysRevB.87.155137}
}

@article{Brabec2021MassivelyParallel,
  author  = {Brabec, Ji{\v{r}}{\'i}
             and Brandejs, Jan
             and Kowalski, Karol
             and Xantheas, Sotiris
             and Legeza, {\"O}rs
             and Veis, Libor},
  title   = {{Massively Parallel Quantum Chemical Density Matrix
             Renormalization Group Method}},
  journal = {Journal of Computational Chemistry},
  volume  = {42},
  pages   = {534--544},
  year    = {2021},
  doi     = {10.1002/jcc.26476},
  eprint  = {2001.04890},
  archivePrefix = {arXiv},
  primaryClass  = {physics.chem-ph}
}

@inproceedings{Levy2020DistributedDMRG,
  author    = {Levy, Ryan and Solomonik, Edgar and Clark, Bryan K.},
  title     = {{Distributed-Memory {DMRG} via Sparse and Dense
               Parallel Tensor Contractions}},
  booktitle = {SC20: International Conference for High Performance
               Computing, Networking, Storage and Analysis},
  pages     = {319--332},
  year      = {2020},
  publisher = {IEEE},
  doi       = {10.1109/SC41405.2020.00028},
  eprint    = {2007.05540},
  archivePrefix = {arXiv},
  primaryClass  = {cs.DC}
}

@article{Ganahl2023TPUDMRG,
  author  = {Ganahl, Martin
             and Beall, Jackson
             and Hauru, Markus
             and Lewis, Adam G. M.
             and Wojno, Tomasz
             and Yoo, Jae Hyeon
             and Zou, Yijian
             and Vidal, Guifre},
  title   = {{Density Matrix Renormalization Group with
             Tensor Processing Units}},
  journal = {PRX Quantum},
  volume  = {4},
  number  = {1},
  pages   = {010317},
  year    = {2023},
  doi     = {10.1103/PRXQuantum.4.010317}
}

@article{xiang2024distributed,
  title={Distributed multi-GPU ab initio density matrix renormalization group algorithm with applications to the P-cluster of nitrogenase},
  author={Xiang, Chunyang and Jia, Weile and Fang, Wei-Hai and Li, Zhendong},
  journal={Journal of Chemical Theory and Computation},
  volume={20},
  number={2},
  pages={775--786},
  year={2024},
  publisher={ACS Publications}
}

@article{SEHLSTEDT2026110136,
title = {{The software landscape for the density matrix renormalization group}},
journal = {Computer Physics Communications},
volume = {324},
pages = {110136},
year = {2026},
issn = {0010-4655},
doi = {https://doi.org/10.1016/j.cpc.2026.110136},
author = {Per Sehlstedt and Jan Brandejs and Paolo Bientinesi and Lars Karlsson},
}

@article{zhai2023block2,
  title={{Block2: A comprehensive open source framework to develop and apply state-of-the-art DMRG algorithms in electronic structure and beyond}},
  author={Zhai, Huanchen and Larsson, Henrik R and Lee, Seunghoon and Cui, Zhi-Hao and Zhu, Tianyu and Sun, Chong and Peng, Linqing and Peng, Ruojing and Liao, Ke and T{\"o}lle, Johannes and others},
  journal={The Journal of Chemical Physics},
  volume={159},
  number={23},
  year={2023},
  publisher={AIP Publishing}
}

@article{CheMPS2cite1,
    author = {Sebastian Wouters and Ward Poelmans and Paul W. Ayers and Dimitri {Van Neck}},
    title = {{CheMPS2: a free open-source spin-adapted implementation of the density matrix renormalization group for ab initio quantum chemistry}},
    journal = {Computer Physics Communications},
    year = {2014},
    volume = {185},
    number = {6},
    pages = {1501-1514},
    doi = {10.1016/j.cpc.2014.01.019}
}

@article{SciPostPhysCodeb.4,
	title = {{The ITensor Software Library for Tensor Network Calculations}},
	pages = {4},
	author = {Fishman, Matthew and White, Steven and Stoudenmire, Edwin Miles},
	journal = {SciPost Phys. Codebases},
	year = {2022},
	publisher = {SciPost},
	doi = {10.21468/SciPostPhysCodeb.4},
	url = {https://scipost.org/10.21468/SciPostPhysCodeb.4}
}

@misc{yamada2026gappedtopologicalspinorbitalliquid,
    title={{Gapped topological spin-orbital liquid on the honeycomb lattice}},
    author={Masahiko G. Yamada},
    year={2026},
    eprint={2601.06549},
    archivePrefix={arXiv},
    primaryClass={cond-mat.str-el},
    url={https://arxiv.org/abs/2601.06549}, 
}

@article{Alvarez_The_density_matrix_2009,
author = {Alvarez, G.},
doi = {10.1016/j.cpc.2009.02.016},
journal = {Computer Physics Communications},
month = sep,
number = {9},
pages = {1572--1578},
title = {{The density matrix renormalization group for strongly correlated electron systems: A generic implementation}},
volume = {180},
year = {2009}
}

@Article{tenpy2024,
    title={{Tensor network Python (TeNPy) version 1}},
    author={Johannes Hauschild and Jakob Unfried and Sajant Anand and Bartholomew Andrews and Marcus Bintz and Umberto Borla and Stefan Divic and Markus Drescher and Jan Geiger and Martin Hefel and Kévin Hémery and Wilhelm Kadow and Jack Kemp and Nico Kirchner and Vincent S. Liu and Gunnar Möller and Daniel Parker and Michael Rader and Anton Romen and Samuel Scalet and Leon Schoonderwoerd and Maximilian Schulz and Tomohiro Soejima and Philipp Thoma and Yantao Wu and Philip Zechmann and Ludwig Zweng and Roger S. K. Mong and Michael P. Zaletel and Frank Pollmann},
    journal={SciPost Phys. Codebases},
    pages={41},
    year={2024},
    publisher={SciPost},
    doi={10.21468/SciPostPhysCodeb.41},
    url={https://scipost.org/10.21468/SciPostPhysCodeb.41},
}

@article{szenes2025qcmaquis,
  title={{QCMaquis 4.0: multipurpose electronic, vibrational, and vibronic structure and dynamics calculations with the density matrix renormalization group}},
  author={Szenes, Kalman and Glaser, Nina and Erakovic, Mihael and Barandun, Valentin and Morchen, Maximilian and Feldmann, Robin and Battaglia, Stefano and Baiardi, Alberto and Reiher, Markus},
  journal={The Journal of Physical Chemistry A},
  volume={129},
  number={32},
  pages={7549--7574},
  year={2025},
  publisher={ACS Publications}
}

@article{grigori2026dmrg,
  title={{An additive two-level parallel variant of the DMRG algorithm with coarse-space correction}},
  author={Grigori, Laura and Hassan, Muhammad},
  journal={SIAM Journal on Scientific Computing},
  volume={48},
  number={3},
  pages={A1312--A1337},
  year={2026},
  publisher={SIAM}
}

@article{zhai2021pdmrg,
    author = {Zhai, Huanchen and Chan, Garnet Kin-Lic},
    title = {Low communication high performance ab initio density matrix renormalization group algorithms},
    journal = {The Journal of Chemical Physics},
    volume = {154},
    number = {22},
    pages = {224116},
    year = {2021},
    month = {06},
    issn = {0021-9606},
    doi = {10.1063/5.0050902},
    url = {https://doi.org/10.1063/5.0050902},
}

@article{chen2021dmrg_adaptive_bndry,
  title={Real-space parallel density matrix renormalization group with adaptive boundaries},
  author={Chen, Fu-Zhou and Cheng, Chen and Luo, Hong-Gang},
  journal={Chinese Physics B},
  volume={30},
  number={8},
  pages={080202},
  year={2021},
  publisher={Chinese Physical Society and IOP Publishing Ltd}
}

@article{PhysRevB.93.144411,
  title = {{Spin liquid nature in the Heisenberg ${J}_{1}\ensuremath{-}{J}_{2}$ triangular antiferromagnet}},
  author = {Iqbal, Yasir and Hu, Wen-Jun and Thomale, Ronny and Poilblanc, Didier and Becca, Federico},
  journal = {Phys. Rev. B},
  volume = {93},
  issue = {14},
  pages = {144411},
  numpages = {14},
  year = {2016},
  month = {Apr},
  publisher = {American Physical Society},
  doi = {10.1103/PhysRevB.93.144411},
  url = {https://link.aps.org/doi/10.1103/PhysRevB.93.144411}
}

@article{stoudenmire2012twodims,
  title={Studying two-dimensional systems with the density matrix renormalization group},
  author={Stoudenmire, Edwin M and White, Steven R},
  journal={Annu. Rev. Condens. Matter Phys.},
  volume={3},
  number={1},
  pages={111--128},
  year={2012},
  publisher={Annual Reviews}
}

\end{document}